\documentclass{article}

\usepackage{arxiv}

\usepackage[utf8]{inputenc} 
\usepackage[T1]{fontenc}    
\usepackage{hyperref}       
\usepackage{url}            
\usepackage{booktabs}       
\usepackage{amsfonts}       
\usepackage{microtype}      
\usepackage{lipsum}
\usepackage{graphicx}
\graphicspath{ {./figures/} }

\usepackage{subcaption} 
\usepackage{xspace}
\usepackage{amsmath}
\usepackage{siunitx}
\usepackage{multirow}
\usepackage{adjustbox}
\usepackage{mathtools}

\DeclareSIUnit\bar{bar}

\NewDocumentCommand \suite {m} {\texttt{#1}}

\usepackage{chemformula}

\usepackage{cleveref}

\usepackage{amssymb}

\usepackage{blkarray}

\usepackage{multicol}
\usepackage[table]{xcolor}

\usepackage[acronym]{glossaries}

\newacronym{dd}{DD}{data-driven}
\newacronym[plural=NNs, firstplural=neural networks]{nn}{NN}{neural network}
\newacronym{gem}{GEM}{Gibbs energy minimization}
\newacronym{kkt}{KKT}{Karush--Kuhn-Tucker}
\newacronym{mae}{MAE}{mean absolute error}
\newacronym{mape}{MAPE}{mean absolute percentage error}
\newacronym{ml}{ML}{machine learning}
\newacronym[plural=PINNs, firstplural=physics-informed neural networks]{pinn}{PINN}{physics-informed neural network}

\title{Physics-informed neural networks for Gibbs energy minimization: From single-phase, fixed-feed to multiphase equilibrium}

\author{
	Leonardo Boledi \textsuperscript{1,*}, \quad Jenna Poonoosamy \textsuperscript{1} \vspace*{2mm} \\
	\textsuperscript{1}{Institute of Fusion Energy and Nuclear Waste Management (IFN-2), Forschungszentrum Jülich GmbH} \\
	\textsuperscript{*}{Corresponding author: \texttt{l.boledi@fz-juelich.de}}\\
}

\begin{document}
	
	\maketitle
	
	\begin{abstract}
		Neural networks for chemical equilibrium can accelerate reactive flow simulations, but data-driven (DD) approaches require labelled equilibrium solutions and do not guarantee element balance. We introduce GEM-PINNs, physics-informed neural networks that learn the equilibrium composition as a function of temperature, pressure, and feed by solving the Gibbs energy minimization (GEM) problem directly, without equilibrium data. We examine two ways of enforcing the element balance: an augmented Lagrangian penalty in the loss function, and a null-space parametrization of the reaction extents, which satisfies the balance by construction. Pure phases that may appear or disappear, such as precipitating solids or a separate fluid phase, are treated through the complementarity conditions of the optimality system, since smooth activation functions cannot exactly reproduce them. We test the GEM-PINNs on four chemical systems of increasing complexity, from fixed-feed methane combustion with an ideal gas to the multiphase \ch{CO2}--brine--calcite system with the Pitzer electrolyte model, and compare them with DD networks of the same size. With the null-space parametrization, the GEM-PINNs match or outperform the DD networks in species accuracy and phase identification, satisfy the element balance to machine precision, and show Gibbs energy gaps that are practically zero and never negative, i.e., physically consistent compositions. This comes at the cost of longer training, up to 15 times slower per epoch, but once trained the GEM-PINNs are up to 1,514 times faster than \suite{Reaktoro} on 48 parallel processes. These results make GEM-PINNs promising surrogates for coupled simulations involving chemical equilibrium.
	\end{abstract}

    \section{Introduction}
    \label{sec:section1}
    
    Computational chemistry spans a wide range of applications, from geological \ch{CO2} sequestration to combustion and process engineering \cite{xu_reactive_2011, oran_detailed_1981}, such as steam reforming \cite{de_souza_thermodynamic_2014}. In each setting, coupling flow and chemical solvers requires solving equilibrium and kinetic calculations at every mesh cell and time step, amounting to millions to billions of evaluations over a single simulation \cite{leal_overview_2017}. This chemistry solve is typically the dominant cost: Leal et al.\ report that the chemical solver can require up to 10,000$\times$ the computational cost of the fluid counterpart in reactive transport simulations \cite{leal_accelerating_2020}; a comparable bottleneck is documented in reacting-flow CFD, where finite-rate chemistry integration alone can consume 75--99\% of total simulation runtime \cite{stone_accelerating_2018}; and in process/reservoir simulations, flash calculations account for up to 70\% of total computational time \cite{li_acceleration_2019}. This cost is increasingly taxing when repeated simulations are required, as in uncertainty propagation, sensitivity analysis, or design optimization \cite{kolditz_digitalisation_2023}, motivating the development of efficient surrogate models for chemical equilibrium and kinetics calculations.
    
    Surrogate models for chemical kinetics have been studied extensively, evolving from lookup tables, such as the in situ adaptive tabulation method \cite{pope_computationally_1997}, to modern \gls{ml} approaches that learn reaction pathways or the time-integration operator of the governing differential equations directly from data \cite{zhang_deep_2020, ji_autonomous_2021}. These topics are covered by dedicated reviews, e.g., in the framework of combustion and plasma chemistry \cite{ihme_combustion_2022, trieschmann_machine_2023}, and are not the focus of this study. Here, we instead address chemical equilibrium via \gls{gem}: rather than computing the time-integration operator of a reactive system, we compute its equilibrium by solving a constrained nonlinear optimization problem \cite{white_chemical_1958}.
    
    Surrogate models for chemical equilibrium have followed a similar path. As with kinetics, research has progressively shifted from fast lookup tables, see \cite{de_lucia_poet_2021}, towards \gls{ml} approaches, including gradient boosting and random forests for supercritical water gasification \cite{hou_prediction_2026}, deep \glspl{nn} for dissociation reactions \cite{novello_accelerating_2022}, and Kolmogorov-Arnold networks for non-ideal ternary solid solutions \cite{boledi_kolmogorovarnold_2026}. However, purely data-driven surrogates offer no guarantee that a predicted equilibrium composition satisfies element balance, and violations can lead to error accumulation through the coupled simulation. Existing approaches address this by reverting to the original solver whenever a consistency check fails \cite{de_lucia_dectree_2021},  but each fallback call erodes the surrogate's speed advantage and requires maintaining both solvers within the simulation. \Glspl{pinn} offer a way to enforce these constraints by construction, potentially removing the need for a fallback mechanism.
    
    Since their introduction in 2019 \cite{raissi_physics-informed_2019}, \glspl{pinn} have been successfully applied to multiple research domains, including turbulent flows \cite{eivazi_physics-informed_2022}, hemodynamics \cite{sarabian_physics-informed_2022}, and solid mechanics \cite{hu_physics-informed_2024}. In particular, embedding physical constraints directly into a network's architecture or loss function can enforce conservation laws to within machine precision \cite{beucler_enforcing_2021}. In a thermodynamic setting, hard-constrained \glspl{pinn} have been shown to strictly satisfy the governing equations and outperform their data-driven counterparts by an order of magnitude in prediction accuracy \cite{sahoo_physics-informed_2026}. Despite this success, applications to chemical equilibrium remain narrow. Dutta et al.\ embed mass conservation into a \gls{pinn}'s loss but supply the equilibrium state itself as a known boundary condition \cite{dutta_physics-informed_2026}, while purely data-driven equilibrium surrogates require explicit physics-based constraints to avoid error accumulation over repeated predictions \cite{silva_rapid_2025}. To our knowledge, no fully unsupervised \gls{pinn} has been applied to the equilibrium, element-balance-constrained \gls{gem} problem.
    
    In this work, we introduce GEM-PINNs, physics-informed neural networks for the \gls{gem} problem of chemical equilibrium. We analyze the performance of GEM-PINNs on four setups: a methane combustion reaction \cite{leal2015reaktoro}, a steam reforming problem without and with coke formation \cite{pashchenko_thermodynamic_2021}, and the injection of \ch{CO2} into brine with calcite dissolution. The problems are chosen in order of increasing computational complexity, ranging from a fixed-feed, single-phase reaction to a multiphase electrolyte system with non-ideal fluid and aqueous phase models. In particular, we examine how to embed the \gls{gem} constraints, i.e., element balance and species non-negativity, into the loss function and the network architecture. We consider a soft-constraint formulation based on the augmented Lagrangian method \cite{lu_physics-informed_2021}, and a hard-constraint formulation based on a null-space parameterization of the reaction extent \cite{smith_chemical_1982}. All GEM-PINNs are then compared against a purely data-driven \gls{nn} baseline to assess the benefits and limitations of the physics-informed formulation.
    
    This article is structured as follows: \Cref{sec:section2} introduces the \gls{gem} problem and the examined chemical systems. The GEM-PINN formulations are discussed in \Cref{sec:section3}. Then, we examine the performance of GEM-PINNs on the four test cases in \Cref{sec:section4}. Finally, \Cref{sec:section5} summarizes our findings and discusses future research directions.

    \section{Chemical equilibrium problem and systems}
    \label{sec:section2}
    
    In this section, we introduce the chemical equilibrium formulation via \gls{gem} and the four test cases used to assess the GEM-PINNs. We underline that the test cases are not chosen to represent each chemical system with the highest physical fidelity, but to introduce increasing challenges for the constraint formulations of the GEM-PINNs. Accordingly, the first gas-phase cases assume ideal-gas behavior, even where real-gas effects would be non-negligible, and non-ideal gas behavior is introduced only in the final test case.
    
    A chemical system is a collection of $N$ chemical species distributed among one or more phases. The species are collected in the vector $\boldsymbol{\mathbf{\alpha}} = [\alpha_1, \dots, \alpha_N]^\top$, and each represents a composition of chemical elements $\epsilon_c$, $c=1,\dots,C$. The system is described by its formula matrix
    \begin{equation}
        A
        =
        \begin{bmatrix}
            A_{1,1} & A_{1,2} & \cdots & A_{1,N} \\
            A_{2,1} & A_{2,2} & \cdots & A_{2,N} \\
            \vdots  & \vdots  & \ddots & \vdots  \\
            A_{C,1} & A_{C,2} & \cdots & A_{C,N}
        \end{bmatrix},
    \end{equation}
    where $A_{c,i}$ is the coefficient of element $\epsilon_c$ in species $\alpha_i$. The vector $\mathbf{n} = [n_1, \dots, n_N]^\top$ collects the molar amounts of the species, and $\mathbf{b} = [b_1, \dots, b_C]^\top$ the molar amounts of the elements. Consider a closed system at constant temperature $T$ and pressure $P$. Its equilibrium state, i.e., the state of zero net reaction rates, corresponds to the global minimum of the Gibbs energy $G$. Given $T$, $P$, and $\mathbf{b}$, the equilibrium composition $\mathbf{n}$ is the solution of
    \begin{equation}
        \min_{\mathbf{n}} G(\mathbf{n}) = \min_{\mathbf{n}} \sum_{i=1}^N n_i \mu_i(\mathbf{n}), \quad \textnormal{subject to} \quad
        \begin{cases} A\mathbf{n} = \mathbf{b}, \\ n_i \geq 0, \quad\forall i, \end{cases}
        \label{eq:gibbs}
    \end{equation}
    where the chemical potential of each species is
    \begin{equation}
        \mu_i \coloneq \mu_i^0(T,P) + RT\ln a_i(\mathbf{n},T,P), \quad\forall i.
    \end{equation}
    Here, $\mu_i^0$ is the standard chemical potential, $R$ is the universal gas constant, and $a_i$ is the activity of species $i$, which depends on the composition of the phase the species belongs to. The two constraints enforce element mass conservation and non-negativity of the species amounts. The map $(T, P, \mathbf{b}) \mapsto \mathbf{n}$ defined by \Cref{eq:gibbs} is the target of this work: the GEM-PINNs approximate this map by minimizing the Gibbs energy directly rather than fitting precomputed equilibrium compositions. For further details on chemical equilibrium theory and computational approaches, we refer to \cite{white_chemical_1958, leal_overview_2017}.
    
    \subsection{Methane combustion}
    \label{sec:case_combustion}
    
    The first test case is the combustion of methane in oxygen, following the first example in the \suite{Reaktoro} user guide \cite{leal2015reaktoro}. The system consists of a single gaseous phase with $N=6$ species, \ch{CH4}, \ch{O2}, \ch{CO2}, \ch{CO}, \ch{H2O}, and \ch{H2}, composed of $C=3$ elements, \ch{H}, \ch{C}, and \ch{O}. The feed is fixed at \SI{1}{\mol} of \ch{CH4} and 0.5~mol of \ch{O2}, so that the element amounts $\mathbf{b} = [4, 1, 1]^\top$~mol (H, C, O) are constant. Only temperature and pressure vary, $T \in [900, 1500]$~K and $P \in [1, 200]$~bar. The gas is modeled as an ideal mixture with activity $a_i = (n_i / \sum_g n_g)\,(P / P^0)$ and reference pressure $P^0 = \SI{1}{\bar}$. The total Gibbs energy then reads
    \begin{equation}
        G(\mathbf{n}; T, P) = \sum_{i=1}^{N} n_i \left[ \mu_i^0(T) + RT \ln\!\left(\frac{n_i}{\sum_{g=1}^{N} n_g}\right) + RT \ln\!\left(\frac{P}{P^0}\right) \right],
        \label{eq:gibbs_gas}
    \end{equation}
    where the standard chemical potentials $\mu_i^0(T)$ are taken from the NASA CEA thermodynamic database \cite{gordon_computer_1994, mcbride_computer_1996}.
    
    This test case is the simplest of the four: the ideal-gas assumption gives the simplest activity model, for which $G$ is convex and the minimizer is unique \cite{white_chemical_1958}. By selecting an identical right-hand side $\mathbf{b}$ of the element balance for every point, it also isolates the constraint formulation from the effects of variable feed.
    
    \subsection{Steam reforming}
    \label{sec:steam_reforming}
    
    The second test case is the steam reforming of methane \cite{farshchi_tabrizi_thermodynamic_2015}. The system consists of a single gaseous phase with $N=5$ species, \ch{CH4}, \ch{H2O}, \ch{CO}, \ch{CO2}, and \ch{H2}, composed of $C=3$ elements, \ch{H}, \ch{C}, and \ch{O}. The feed consists of \SI{1}{\mol} of \ch{CH4} and $S/C$~mol of \ch{H2O}, where $S/C$ is the steam-to-carbon ratio, so that the element amounts $\mathbf{b} = [4 + 2\,S/C,\; 1,\; S/C]^\top$~mol (H, C, O) vary with the feed. Temperature, pressure, and feed all vary, $T \in [800, 1200]$~K, $P \in [1, 30]$~bar, and $S/C \in [1.5, 5.0]$. The gas is modeled as an ideal mixture, so that $G$ takes the same form as in \Cref{eq:gibbs_gas}, with standard chemical potentials $\mu_i^0(T)$ from the NASA CEA database.
    
    Unlike the previous system, the right-hand side $\mathbf{b}$ of the element balance differs for every sample, so the constraint depends on the network input. The activity model is unchanged, which separates the effect of variable feed from that of non-ideal phases. Solid carbon is excluded by construction, although it can form at low temperatures and low $S/C$ ratios \cite{pashchenko_thermodynamic_2021}; its formation is treated in the next test case.
    
    \subsection{Steam reforming with solid carbon}
    \label{sec:steam_reforming_graphite}
    
    The third test case extends the steam reforming problem of \Cref{sec:steam_reforming} to include the formation of coke. The system consists of the same gaseous phase with 5 species, \ch{CH4}, \ch{H2O}, \ch{CO}, \ch{CO2}, and \ch{H2}, and a pure solid phase, \ch{C(s)}, for a total of $N=6$ species composed of the same $C=3$ elements. The feed is parametrized as before, with \SI{1}{\mol} of \ch{CH4} and $S/C$~mol of \ch{H2O}, so that $\mathbf{b} = [4 + 2\,S/C,\; 1,\; S/C]^\top$~mol (H, C, O). The range of $S/C$ is extended towards lower steam content, where carbon formation is favored \cite{pashchenko_thermodynamic_2021}, $T \in [800, 1200]$~K, $P \in [1, 30]$~bar, and $S/C \in [0.3, 3.0]$.
    
    The gas is again modeled as an ideal mixture, while coke is a pure solid with unit activity and a pressure-independent standard chemical potential. The total Gibbs energy then reads
    \begin{equation}
        G(\mathbf{n}; T, P) = \sum_{i\in\mathcal{G}} n_i \left[ \mu_i^0(T) + RT \ln\!\left(\frac{n_i}{\sum_{g\in\mathcal{G}} n_g}\right) + RT \ln\!\left(\frac{P}{P^0}\right) \right] + n_\mathrm{C(s)}\, \mu_\mathrm{C(s)}^0(T),
        \label{eq:gibbs_coke}
    \end{equation}
    where $\mathcal{G}$ is the set of gaseous species and $n_\mathrm{C(s)}$ is the amount of solid carbon. All the standard chemical potentials are taken from the NASA CEA database.
    
    Coke forms only where the carbon activity of the gas-only equilibrium would exceed one. Elsewhere $n_\mathrm{C(s)} = 0$ exactly, and the solution coincides with that of \Cref{sec:steam_reforming}. This test case therefore introduces a phase that appears and disappears within the input domain: the non-negativity constraint on $n_\mathrm{C(s)}$ is active over part of the domain, and the map $(T, P, S/C) \mapsto \mathbf{n}$ has a kink at the boundary of the carbon-forming region. By adding a linear term to the total Gibbs energy, the problem remains convex.
    
    \subsection{\ch{CO2} injection into brine with calcite dissolution}
    \label{sec:co2_brine}
    
    The fourth test case is the injection of \ch{CO2} into a \ch{NaCl} brine in contact with calcite, a prototypical problem in geological \ch{CO2} sequestration and enhanced oil recovery \cite{xu_reactive_2011}, following the examples in the \suite{Reaktoro} user guide \cite{leal2015reaktoro}. The system consists of three phases: an aqueous electrolyte with $N_a=9$ species, \ch{H2O}, \ch{H+}, \ch{OH-}, \ch{CO2(aq)}, \ch{HCO3-}, \ch{CO3^{2-}}, \ch{Ca^{2+}}, \ch{Na+}, and \ch{Cl-}; a \ch{CO2}-rich fluid phase, \ch{CO2(g)}; and a pure calcite phase, \ch{CaCO3}. In total, $N=11$ species are composed of $C=6$ elements, \ch{H}, \ch{C}, \ch{O}, \ch{Ca}, \ch{Na}, and \ch{Cl}.
    
    All amounts refer to \SI{1}{\kg} of water, i.e., $n_w \approx \SI{55.5}{\mol}$. The inputs are temperature, pressure, \ch{NaCl} molality $m_{\ch{NaCl}}$, and the initial amounts of \ch{CO2} and calcite, $T \in [308, 373]$~K, $P \in [50, 300]$~bar, $m_{\ch{NaCl}} \in [0.01, 4]$~mol/kg, $n_{\ch{CO2}}^0 \in [0.1, 3]$~mol, and $n_{\mathrm{cc}}^0 \in [0.01, 0.1]$~mol. The element amounts are $\mathbf{b} = [2n_w,\; n_{\ch{CO2}}^0 + n_{\mathrm{cc}}^0,\; n_w + 2n_{\ch{CO2}}^0 + 3n_{\mathrm{cc}}^0,\; n_{\mathrm{cc}}^0,\; m_{\ch{NaCl}},\; m_{\ch{NaCl}}]^\top$ (H, C, O, Ca, Na, Cl). For \SI{1}{\kg} of water, the amounts of \ch{Na+} and \ch{Cl-} equal $m_{\ch{NaCl}}$ in mol. For the selected temperature and pressure ranges, the water content remains at most about \SI{3}{mol\percent} \cite{spycher_co2-h2o_2003}, therefore the fluid is modeled as pure \ch{CO2} with the Peng--Robinson equation of state \cite{peng_new_1976}.
    
    The total Gibbs energy reads
    \begin{equation}
    \begin{split}
        G(\mathbf{n}; T, P) ={}& \underbrace{n_w \left[ \mu_w^0(T,P) + RT \ln a_w \right] + \sum_{s \in \mathcal{S}} n_s \left[ \mu_s^0(T,P) + RT \ln\!\left( m_s \gamma_s \right) \right]}_{G_\mathrm{aq}} \\
        &+ \underbrace{n_f \left[ \mu_{\ch{CO2}}^0(T) + RT \ln\!\left( \frac{\varphi\, P}{P^0} \right) \right]}_{G_\mathrm{f}}
        + \underbrace{n_\mathrm{cc}\, \mu_\mathrm{cc}^0(T,P)}_{G_\mathrm{cc}},
    \end{split}
    \label{eq:g_total}
    \end{equation}
    where $\mathcal{S}$ is the set of aqueous solutes, $m_s = n_s / (n_w M_w)$ their molalities with $M_w$ the molar mass of water, and $n_f$ and $n_{\mathrm{cc}}$ the amounts of fluid \ch{CO2} and calcite. The water activity $a_w$ and the activity coefficients $\gamma_s$ follow from the Pitzer ion-interaction model \cite{pitzer_thermodynamics_1973}, with the parameters of the \suite{PHREEQC} database \cite{appelo_equations_2014, appelo_principles_2015}. The aqueous contribution in \Cref{eq:g_total} can be expressed in terms of the excess Gibbs energy
    \begin{equation}
        \frac{G_\mathrm{aq}}{RT} = \frac{n_w \mu_w^0}{RT} + \sum_{s \in \mathcal{S}} n_s \left( \frac{\mu_s^0}{RT} + \ln m_s - 1 \right) + \frac{G^\mathrm{ex}}{RT}, \label{eq:g_aq_ex}
    \end{equation}
    where the $-1$ is the ideal contribution of the solvent on the molality scale. This is the form we employ for the GEM-PINN.
    
    This case combines the main difficulties of the previous ones. The aqueous phase is a non-ideal electrolyte whose activity coefficients depend on all molalities, and the fluid and the calcite can both completely dissolve. It is also the most demanding to implement: $G^\mathrm{ex}$ is a function of all molalities and temperature, combining binary and mixing interaction parameters for the ionic and neutral species with a temperature-dependent Debye--H\"uckel term.

    \section{Physics-informed neural networks for chemical equilibrium: GEM-PINNs}
    \label{sec:section3}
    
    \begin{figure}
        \centering
        \includegraphics[width=0.8\textwidth]{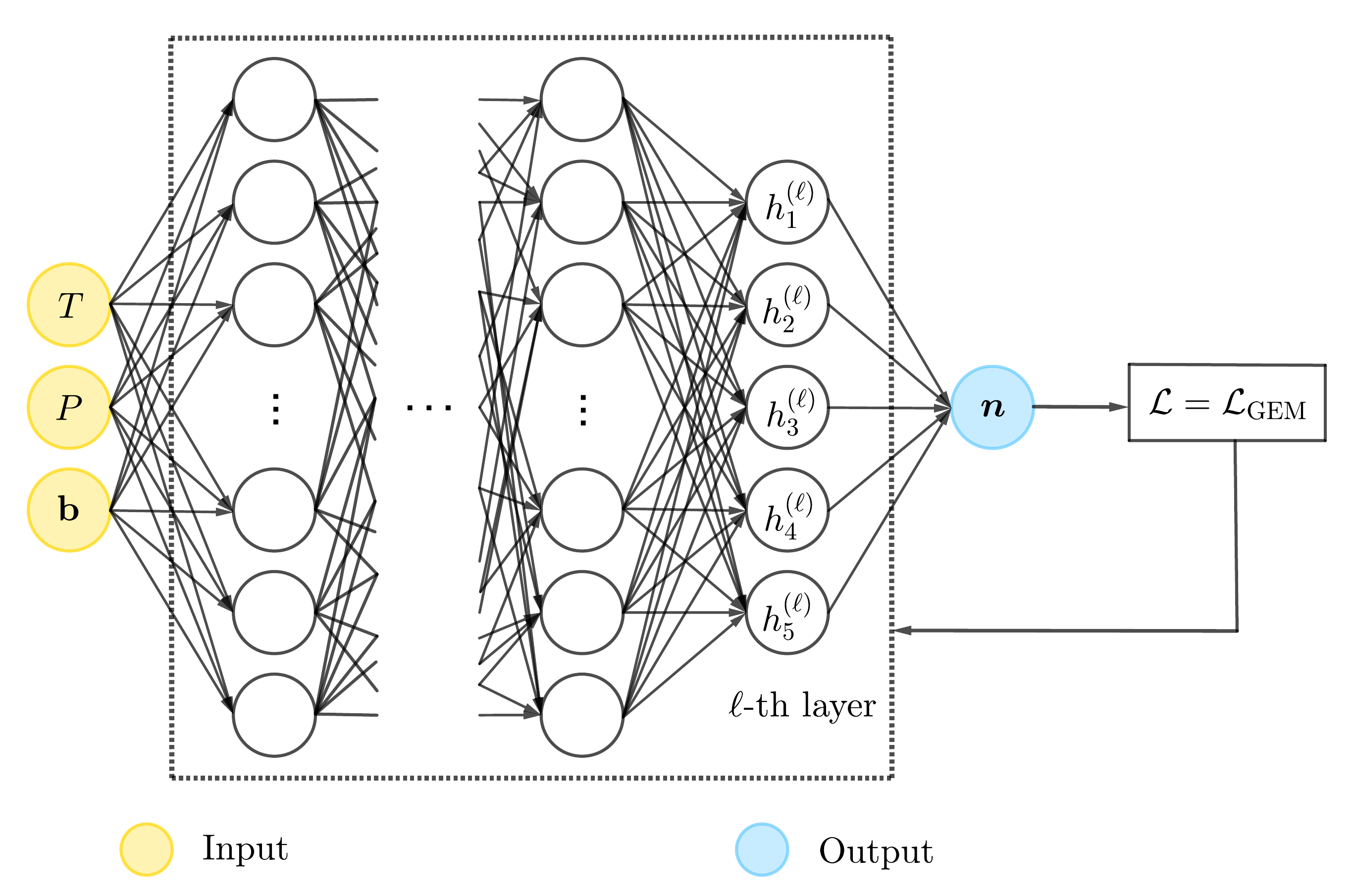}
        \caption{Sketch of a GEM-PINN. The network maps the input conditions to the equilibrium species amounts $\mathbf{n}$. The loss function is built from the Gibbs energy minimization problem in Eq.\ \eqref{eq:gibbs}.}
        \label{fig:nnSketches}
    \end{figure}
    
    After introducing the \gls{gem} problem and the chemical systems, we turn to the GEM-PINNs. We consider fully connected feedforward \glspl{nn} (\Cref{fig:nnSketches}). A network takes as input the vector $\mathbf{x} \in \mathcal{X} \subseteq \mathbb{R}_+^p$ of conditions defining a chemical system. Its output $\mathbf{y} \in \mathbb{R}^q$ is either the vector of equilibrium species amounts $\mathbf{n} \in \mathbb{R}^N$ itself ($q = N$) or a set of variables from which $\mathbf{n}$ is reconstructed, as detailed for each test case below. The network $\mathbf{F}_{\boldsymbol{\theta}} : \mathcal{X} \to \mathbb{R}^q$ is a composition of $L$ hidden layers and one output layer. Setting $\mathbf{h}^{(0)} = \mathbf{x}$, the layers are defined recursively as
    \begin{equation}
        \mathbf{h}^{(\ell)} = \mathbf{f}_\ell\!\left(\mathbf{W}^{(\ell)} \mathbf{h}^{(\ell-1)} + \boldsymbol{\beta}^{(\ell)}\right), \quad \ell = 1, \dots, L + 1, \qquad \mathbf{F}_{\boldsymbol{\theta}}(\mathbf{x}) = \mathbf{h}^{(L+1)},
    \end{equation}
    where $\mathbf{W}^{(\ell)}$ and $\boldsymbol{\beta}^{(\ell)}$ are the weight matrix and bias vector of layer $\ell$, and $\mathbf{f}_\ell$ is a component-wise activation function. The trainable parameters (weights and biases) are collected in $\boldsymbol{\theta}$. The extension from classical \glspl{nn} to GEM-PINNs is, at least conceptually, straightforward. No architectural changes are required; only the loss function is modified to embed \Cref{eq:gibbs},
    \begin{equation}
        \mathcal{L} = \omega_\text{data}\mathcal{L}_\text{data} + \omega_\text{GEM}\mathcal{L}_\text{GEM},
    \end{equation}
    where $\mathcal{L}_\text{data}$ is a supervised loss on precomputed equilibrium solutions, $\mathcal{L}_\text{GEM}$ is built from the \gls{gem} problem, and $\omega_\text{data}$ and $\omega_\text{GEM}$ are weighting parameters. The classical data-driven formulation corresponds to $\omega_\text{GEM} = 0$ and the GEM-PINNs to $\omega_\text{data} = 0$. The latter, instead of matching reference solutions, are trained to minimize the Gibbs energy of their own predictions. For a training set $\{\mathbf{x}_j\}_{j=1}^{N_\text{train}}$, this is expressed by the loss term
    \begin{equation}
    \begin{split}
        \mathcal{L}_\text{Gibbs} &= \frac{1}{N_\text{train}}\sum_{j=1}^{N_\text{train}} G(\mathbf{n}_j; T_j, P_j) \\
        &= \frac{1}{N_\text{train}}\sum_{j=1}^{N_\text{train}}\sum_{i=1}^{N} n_{i,j}\left(\mu_i^0(T_j,P_j) + RT_j\ln a_i(\mathbf{n}_j,T_j,P_j)\right),
        \label{eq:gibbs_loss}
    \end{split}
    \end{equation}
    where $\mathbf{n}_j$ denotes the species amounts predicted by the network for the input $\mathbf{x}_j$.
    
    The predicted species amounts $\mathbf{n}_j$ must still satisfy the element balance and non-negativity constraints of \Cref{eq:gibbs}. A common approach in \glspl{pinn} is to enforce constraints softly, by adding penalty terms to the loss \cite{cuomo_scientific_2022}. Soft constraints are easy to implement but are not guaranteed to be satisfied, and their weights require careful tuning to avoid gradient imbalances and an ill-conditioned loss landscape \cite{wang_understanding_2021, krishnapriyan_characterizing_2021}. Alternatively, constraints can be enforced exactly by building them into the network design \cite{beucler_enforcing_2021, sun_surrogate_2020}. Which strategy is appropriate depends on the structure of the chemical system. For instance, when the feed is fixed, the element balance is the same for every input, whereas a varying feed changes the constraint itself from one input to the next. We therefore adopt different constraint-handling strategies as shown next.
    
    \subsection{Methane combustion: augmented Lagrangian}
    \label{sec:pinn_combustion}
    
    In our first test case, the GEM-PINN outputs the natural logarithm of the species amounts, then applies the exponential transformation so that the non-negativity constraint is enforced by construction. This approach is suitable for the gas species, whose amounts are strictly positive at equilibrium. Since the feed $\mathbf{b}$ is fixed, the element balance constraint is enforced softly through an augmented Lagrangian formulation \cite{lu_physics-informed_2021}. Specifically,
    \begin{equation}
        \mathcal{L}_\text{GEM} = \mathcal{L}_\text{Gibbs} + \frac{1}{N_\text{train}}\sum_{j=1}^{N_\text{train}}\left[\boldsymbol{\lambda}^\top(A\mathbf{n}_j - \mathbf{b}) + \frac{\rho}{2}\,\|A\mathbf{n}_j - \mathbf{b}\|^2_2 \right],
    \end{equation}
    where $\boldsymbol{\lambda}$ collects the Lagrange multipliers and $\rho > 0$ is the quadratic penalty parameter. $\mathcal{L}_\text{Gibbs}$ is the loss function associated with the total Gibbs energy (\Cref{eq:gibbs_loss}) with the activity model of \Cref{eq:gibbs_gas}. After each epoch $e$, the multipliers are updated using the mean residual over the epoch
    \begin{equation}
        \boldsymbol{\lambda} \leftarrow \boldsymbol{\lambda} + \rho\, \frac{1}{N_\text{train}} \sum_{j=1}^{N_\text{train}}(A\mathbf{n}^{(e)}_j - \mathbf{b}).
    \end{equation}
    Compared with a pure penalty method, this formulation can reduce the constraint violation with smaller values of $\rho$, which makes training more stable \cite{son_enhanced_2023}.
    
    \subsection{Steam reforming: null-space parametrization}
    \label{sec:pinn_steam}
    
    The second chemical system introduces an additional complexity. As the steam-to-carbon $S / C$ varies over the input points, we have a variable element amount $\mathbf{b}_j$ over the $N_\text{train}$ training points. A possible solution could employ a dual \gls{nn} to predict the Lagrange multipliers based on the inputs, but we opt for a different strategy. Namely, we follow the null-space parametrization in \cite{smith_chemical_1982, smith_gibbs_nodate}. Let $r$ denote the rank of $A$. The solution set of the consistent linear system $A\mathbf{n}=\mathbf{b}$ is the affine subspace
    \begin{equation}
        \mathcal{S} = \left\{\mathbf{n}_p + \mathbf{v} \mid \mathbf{v}\in\ker{(A)}\right\},
    \end{equation}
    where $\mathbf{n}_{p}$ is a particular solution of the system. In other words, any species vector $\mathbf{n}$ satisfying element balance can be written as
    \begin{equation}
        \mathbf{n} = \mathbf{n}_{p} + Z\boldsymbol{\xi},
        \label{eq:null_space_solution}
    \end{equation}
    where $Z\in\mathbb{R}^{N\times(N-r)}$ contains linearly independent basis vectors spanning the null space of $A$ and $\boldsymbol{\xi}\in\mathbb{R}^{N-r}$ is an arbitrary vector of coefficients.
    
    For this chemical system, we have
    \begin{equation}
        A =
        \begin{blockarray}{cccccc}
              & \ch{CH4} & \ch{H2O} & \ch{CO} & \ch{H2} & \ch{CO2} \\
            \begin{block}{c[ccccc]}
            \ch{C} & 1 & 0 & 1 & 0 & 1 \\
            \ch{H} & 4 & 2 & 0 & 2 & 0 \\
            \ch{O} & 0 & 1 & 1 & 0 & 2 \\
            \end{block}
        \end{blockarray},
        \qquad
        \mathbf{b}_j =
        \begin{blockarray}{cc}
              & \\
            \begin{block}{c[c]}
            \ch{C} & 1 \\
            \ch{H} & 4 + 2\,(S/C)_j \\
            \ch{O} & (S/C)_j \\
            \end{block}
        \end{blockarray},
        \label{eq:A_b_steam}
    \end{equation}
    where $(S/C)_j$ is the steam-to-carbon ratio of input $j$. We then choose
    \begin{equation}
        Z = \begin{bmatrix}
            -1 & 0 \\
            -1 & -1 \\
            1 & -1 \\
            3 & 1 \\
            0 & 1
        \end{bmatrix}, \qquad
        \mathbf{n}_{p,j} = \begin{bmatrix}
            1 \\
            (S/C)_j \\
            0 \\
            0 \\
            0
        \end{bmatrix}.
    \end{equation}
    Note that the two columns of $Z$ correspond to the stoichiometric coefficients of the two chemical reactions of the system
    \begin{equation}
    \begin{split}
        \ch{CH4} + \ch{H2O} &\rightleftharpoons \ch{CO} + 3\,\ch{H2}, \\
        \ch{CO} + \ch{H2O} &\rightleftharpoons \ch{CO2} + \ch{H2},
    \end{split}
    \end{equation}
    thus simplifying the process of finding the basis vectors. For readability, we write the components of $\boldsymbol{\xi}_j$ as $\xi_1,\dots,\xi_{N-r}$, omitting the sample index.  From \Cref{eq:null_space_solution}, it follows that
    \begin{equation}
        \mathbf{n}_j =
        \begin{bmatrix}
            1 - \xi_{1} \\
            (S/C)_j - \xi_{1} - \xi_{2} \\
            \xi_{1} - \xi_{2} \\
            3\xi_{1} + \xi_{2} \\
            \xi_{2}
        \end{bmatrix}.
    \end{equation}
    As the species amounts must be non-negative, $\boldsymbol{\xi}_j$ is restricted to the polytope
    \begin{equation}
        \mathcal{P}_j = \left\{ \boldsymbol{\xi}\in\mathbb{R}^2 \,\middle|\, 0 \le \xi_1 \le \min\!\big(1, (S/C)_j\big),\; 0 \le \xi_2 \le \min\!\big(\xi_1, (S/C)_j - \xi_1\big) \right\},
    \end{equation}
    which we enforce by scaling the sigmoid outputs of the last layer with these bounds, so that $\boldsymbol{\xi}_j$ lies in the interior of $\mathcal{P}_j$ and all species amounts are strictly positive. Thus the loss function for this system is simply
    \begin{equation}
        \mathcal{L}_\text{GEM} = \mathcal{L}_\text{Gibbs},
    \end{equation}
    i.e., the total Gibbs energy (\Cref{eq:gibbs_loss}) with the activity model of \Cref{eq:gibbs_gas}. This formulation has two advantages. Not only does it satisfy element balance and positivity by construction, but it also reduces the problem dimensionality to $N-r=2$, as the network predicts only two coefficients to reconstruct the species vector.
    
    \subsection{Steam reforming with solid carbon: complementarity-based carbon extent}
    \label{sec:pinn_graphite}
    
    To consider the formation of solid carbon in the steam reforming system, we just need to add one species to the matrix
    \begin{equation}
        A =
        \begin{blockarray}{ccccccc}
              & \ch{CH4} & \ch{H2O} & \ch{CO} & \ch{H2} & \ch{CO2} & \ch{C(s)} \\
            \begin{block}{c[cccccc]}
            \ch{C} & 1 & 0 & 1 & 0 & 1 & 1 \\
            \ch{H} & 4 & 2 & 0 & 2 & 0 & 0 \\
            \ch{O} & 0 & 1 & 1 & 0 & 2 & 0 \\
            \end{block}
        \end{blockarray},
        \label{eq:A_coke}
    \end{equation}
    with no modification to the element amounts $\mathbf{b}_j$. Following the null-space formulation of \Cref{sec:pinn_steam}, we select
    \begin{equation}
        Z = \begin{bmatrix}
            -1 & 0 & -1 \\
            -1 & -1 & 0 \\
            1 & -1 & 0 \\
            3 & 1 & 2 \\
            0 & 1 & 0 \\
            0 & 0 & 1
        \end{bmatrix}, \qquad
        \mathbf{n}_{p,j} = \begin{bmatrix}
            1 \\
            (S/C)_j \\
            0 \\
            0 \\
            0 \\
            0
        \end{bmatrix},
    \end{equation}
    where the third basis vector represents the cracking reaction
    \begin{equation}
        \ch{CH4} \rightleftharpoons \ch{C(s)} + 2\ch{H2}.
    \end{equation}
    Thus, the species vector is
    \begin{equation}
        \mathbf{n}_j =
        \begin{bmatrix}
            1 - \xi_{1} - \xi_{3} \\
            (S/C)_j - \xi_{1} - \xi_{2} \\
            \xi_{1} - \xi_{2} \\
            3\xi_{1} + \xi_{2} + 2\xi_{3} \\
            \xi_{2} \\
            \xi_{3}
        \end{bmatrix},
    \end{equation}
    where the GEM-PINN has to predict only three coefficients instead of the six species. As the species amounts must be non-negative, $\boldsymbol{\xi}_j$ is restricted to the polytope
    \begin{equation}
        \mathcal{P}_j = \left\{ \boldsymbol{\xi}\in\mathbb{R}^3 \,\middle|\,
        \begin{aligned}
            & 0 \le \xi_1 \le \min\!\big(1, (S/C)_j\big),\\
            & 0 \le \xi_2 \le \min\!\big(\xi_1, (S/C)_j - \xi_1\big),\\
            & 0 \le \xi_3 \le 1 - \xi_1
        \end{aligned}
        \right\},
    \end{equation}
    which could be enforced by scaling the sigmoid outputs of the last layer as in the previous system. Note, however, that the solid carbon phase can disappear over part of the input conditions, and a sigmoid activation function would only reach zero asymptotically and return small carbon amounts even in the region where no coke forms.
    
    Instead, we take a different approach where the GEM-PINN predicts only the first two reaction extents $\xi_1$ and $\xi_2$. At fixed $(\xi_1, \xi_2)$, the \gls{kkt} conditions for the solid carbon extent reduce to
    \begin{equation}
        \frac{\partial G}{\partial \xi_3} \ge 0, \qquad \xi_3 \ge 0, \qquad \xi_3\, \frac{\partial G}{\partial \xi_3} = 0,
        \label{eq:complementarity}
    \end{equation}
    see Appendix \ref{sec:appendix_a}. As the solid is a pure phase,
    \begin{equation}
        \frac{\partial G}{\partial\xi_3} = \sum_{i=1}^N\frac{\partial n_i}{\partial\xi_3}\mu_i = -\mu^0_{\ch{CH4}} + 2\mu^0_{\ch{H2}} + \mu^0_{\ch{C(s)}} + RT\ln{\left(\frac{y^2_{\ch{H2}}P/P^0}{y_{\ch{CH4}}}\right)}
        \label{eq:analytic_carbon}
    \end{equation}
    and $y_i = n_i / \sum_{g\in\mathcal{G}} n_g$ denotes the mole fraction of species $i$ in the gas mixture. The GEM-PINN predicts $(\xi_1, \xi_2)$ and then evaluates $\partial G/\partial \xi_3$ at $\xi_3=0$. Since $\partial G/\partial \xi_3$ is strictly increasing in $\xi_3$, a nonnegative value at $\xi_3=0$ means that the minimum sits at $\xi_3=0$, the region without solid carbon. If the value is negative, the equation $\partial G/\partial \xi_3 = 0$ has a unique root in $(0, 1-\xi_1)$, which we find by bisection. In practice, the solve for $\xi_3$ acts as a differentiable layer on top of the network outputs, with gradients obtained through implicit differentiation. 
    
    Once the reaction extents, and thus $\mathbf{n}$, are found, the network minimizes the loss function
    \begin{equation}
        \mathcal{L}_\text{GEM} = \mathcal{L}_\text{Gibbs},
    \end{equation}
    with the activity model of \Cref{eq:gibbs_coke}.
    
    \subsection{\ch{CO2} injection into brine: complementarity for two pure phases}
    \label{sec:pinn_carb}
    
    The last test case introduces a higher number of species and dissolved ions, giving the formula matrix
    \begin{equation}
        \resizebox{0.9\textwidth}{!}{$A =
        \begin{blockarray}{cccccccccccc}
              & \mathrm{H_2O} & \mathrm{H^+} & \mathrm{OH^-} & \mathrm{CO_2(aq)} & \mathrm{HCO_3^-} & \mathrm{CO_3^{2-}} & \mathrm{Ca^{2+}} & \mathrm{Na^+} & \mathrm{Cl^-} & \mathrm{CO_2(g)} & \mathrm{Calcite} \\
            \begin{block}{c[ccccccccccc]}
            \mathrm{H}  & 2 & 1 & 1 & 0 & 1 & 0 & 0 & 0 & 0 & 0 & 0 \\
            \mathrm{C}  & 0 & 0 & 0 & 1 & 1 & 1 & 0 & 0 & 0 & 1 & 1 \\
            \mathrm{O}  & 1 & 0 & 1 & 2 & 3 & 3 & 0 & 0 & 0 & 2 & 3 \\
            \mathrm{Ca} & 0 & 0 & 0 & 0 & 0 & 0 & 1 & 0 & 0 & 0 & 1 \\
            \mathrm{Na} & 0 & 0 & 0 & 0 & 0 & 0 & 0 & 1 & 0 & 0 & 0 \\
            \mathrm{Cl} & 0 & 0 & 0 & 0 & 0 & 0 & 0 & 0 & 1 & 0 & 0 \\
            \end{block}
        \end{blockarray}
        $}
        \label{eq:A_carb}
    \end{equation}
    and element vector $\mathbf{b}_j = [2n_{w},\; n_{\ch{CO2},j}^0 + n_{\mathrm{cc},j}^0,\; n_{w} + 2n_{\ch{CO2},j}^0 + 3n_{\mathrm{cc},j}^0,\; n_{\mathrm{cc},j}^0,\; m_{\ch{NaCl},j},\; m_{\ch{NaCl},j}]^\top$. $A$ has full rank $r=6$ and, following the formulation of \Cref{sec:pinn_steam,sec:pinn_graphite}, the null space has dimension $N-r=5$. For the null-space basis we select 
    \begin{equation}
        Z =
        \begin{blockarray}{cccccc}
            \begin{block}{c[ccccc]}
            \mathrm{H_2O}    & -1 &  0 &  1 & -1 &  0 \\
            \mathrm{H^+}     &  1 &  0 &  0 &  0 &  0 \\
            \mathrm{OH^-}    &  0 &  1 &  0 &  0 &  0 \\
            \mathrm{CO_2(aq)}    & -1 &  1 &  1 & -1 & -1 \\
            \mathrm{HCO_3^-} &  1 & -1 & -2 &  2 &  0 \\
            \mathrm{CO_3^{2-}} & 0 &  0 &  1 &  0 &  0 \\
            \mathrm{Ca^{2+}} &  0 &  0 &  0 &  1 &  0 \\
            \mathrm{Na^+}    &  0 &  0 &  0 &  0 &  0 \\
            \mathrm{Cl^-}    &  0 &  0 &  0 &  0 &  0 \\
            \mathrm{CO_2(g)} &  0 &  0 &  0 &  0 &  1 \\
            \mathrm{Calcite} &  0 &  0 &  0 & -1 &  0 \\
            \end{block}
        \end{blockarray},
        \qquad
        \mathbf{n}_{p,j} =
        \begin{blockarray}{cc}
              & \\
            \begin{block}{c[c]}
              & n_w \\
              & 0 \\
              & 0 \\
              & n^0_{\ch{CO2},j} \\
              & 0 \\
              & 0 \\
              & 0 \\
              & m_{\ch{NaCl},j} \\
              & m_{\ch{NaCl},j} \\
              & 0 \\
              & n^0_{\mathrm{cc},j} \\
            \end{block}
        \end{blockarray},
    \end{equation}
    where $Z$ corresponds to the stoichiometric coefficients of the reactions
    \begin{align}
        \ch{CO2(aq) + H2O} &\rightleftharpoons \ch{H+ + HCO3-}, \nonumber \\
        \ch{HCO3-} &\rightleftharpoons \ch{CO2(aq) + OH-}, \nonumber \\
        2\ch{HCO3-} &\rightleftharpoons \ch{CO3^2- + CO2(aq) + H2O}, \\
        \ch{CaCO3 + CO2(aq) + H2O} &\rightleftharpoons \ch{Ca^2+} +2\ch{ HCO3-},  \nonumber \\
        \ch{CO2(aq)} &\rightleftharpoons \ch{CO2(g)} \nonumber.
    \end{align}
    With this setup, the first three extents represent dissolved species that span multiple orders of magnitude, and the GEM-PINN predicts them in log space, so they are strictly positive. The last two set the amounts of the pure phases, calcite and the \ch{CO2} fluid, which can disappear. The species vector then reads
    \begin{equation}
        \mathbf{n}_{j} =
        \begin{blockarray}{cc}
              & \\
            \begin{block}{c[c]}
              & n_w - \xi_{1} + \xi_{3} - \xi_{4} \\
              & \xi_{1} \\
              & \xi_{2} \\
              & n^0_{\ch{CO2},j} - \xi_{1} + \xi_{2} + \xi_{3} - \xi_{4} - \xi_{5} \\
              & \xi_{1} - \xi_{2} - 2\xi_{3} + 2\xi_{4} \\
              & \xi_{3} \\
              & \xi_{4} \\
              & m_{\ch{NaCl},j} \\
              & m_{\ch{NaCl},j} \\
              & \xi_{5} \\
              & n^0_{\mathrm{cc},j} - \xi_{4} \\
            \end{block}
        \end{blockarray}.
    \end{equation}
    Imposing $\mathbf{n}_j\ge\mathbf{0}$ gives the polytope
    \begin{equation}
        \resizebox{0.8\textwidth}{!}{$
        \mathcal{P}_j = \left\{ \boldsymbol{\xi}\in\mathbb{R}^5 \,\middle|\,
        \begin{aligned}
            & \xi_1 \ge 0, \quad \xi_2 \ge 0, \quad \xi_3 \ge 0,\\
            & \max\!\Big(0,\, -\tfrac{1}{2}\big(\xi_1-\xi_2-2\xi_3\big)\Big)
            \le \xi_4 \\
            & \qquad \le \min\!\Big(
            n^0_{\mathrm{cc},j},\,
            n^0_{\ch{CO2},j} - \xi_1 + \xi_2 + \xi_3,\,
            n_w - \xi_1 + \xi_3
            \Big),\\
            & 0 \le \xi_5 \le
            n^0_{\ch{CO2},j} - \xi_1 + \xi_2 + \xi_3 - \xi_4
        \end{aligned}
        \right\}.
        $}
        \label{eq:polytope_carb}
    \end{equation}
    Most of these bounds are never active at the minimizer, since the positivity of aqueous solutes is guaranteed by the logarithmic term in their chemical potential. Pure phases have no such barrier, because their chemical potential does not depend on their amount. Therefore only the bounds $\xi_5\ge0$ (no \ch{CO2} fluid) and $\xi_4\le n^0_{\mathrm{cc},j}$ (calcite fully dissolved) can be active.
    
    Since sigmoid functions cannot represent these exact values, $(\xi_4,\xi_5)$ are obtained from the complementarity conditions, as in \Cref{sec:pinn_graphite}. The \gls{kkt} conditions at fixed trace extents are
    \begin{equation}
    \begin{aligned}
        \frac{\partial(G/RT)}{\partial\xi_5} &\ge 0, \quad & \xi_5 &\ge 0, \quad & \xi_5\,\frac{\partial(G/RT)}{\partial\xi_5} &= 0,\\
        \frac{\partial(G/RT)}{\partial\xi_4} &\le 0, \quad & \xi_4 &\le n^0_{\mathrm{cc},j}, \quad & (n^0_{\mathrm{cc},j} - \xi_4)\,\frac{\partial(G/RT)}{\partial\xi_4} &= 0,
    \end{aligned}
    \label{eq:complementarity_carb}
    \end{equation}
    where $\partial (G/RT)/\partial \xi_k = \sum_i Z_{i,k}\,\mu_i/RT$ is the dimensionless Gibbs energy of reaction $k$, see Appendix \ref{sec:appendix_b}. The conditions are solved with Newton's method in logarithmic variables. We first solve for calcite assuming no fluid ($\xi_5=0$), which gives either $\partial(G/RT)/\partial\xi_4=0$ or, if the derivative is still negative at the upper bound, complete dissolution ($\xi_4=n^0_{\mathrm{cc},j}$). We then evaluate $\partial(G/RT)/\partial\xi_5$ at this solution. If it is negative, the aqueous \ch{CO2} is supersaturated and the fluid must be present, so both conditions are solved simultaneously. Otherwise, the fluid-free solution holds. As in \Cref{sec:pinn_graphite}, the solver is implemented as a differentiable layer, with gradients obtained through implicit differentiation.
    
    The remaining stationarity conditions for the first three reaction extents complete the \gls{kkt} system of the \gls{gem} problem, and we use their residuals as loss function, namely
    \begin{equation}
        \mathcal{L}_\text{GEM} = \frac{1}{N_\text{train}}\sum_{j=1}^{N_\text{train}}\sum_{k=1}^3 \left[\frac{\partial(G/RT)}{\partial\xi_k}\right]^2,
    \end{equation}
    which vanishes if and only if the predicted extents satisfy the full \gls{kkt} system. This time, we do not minimize $G/RT$ directly because $\partial (G/RT)/\partial \ln\xi_k = \xi_k\, \partial (G/RT)/\partial \xi_k$, so the gradient of the Gibbs loss with respect to each reaction extent is weighted by its tiny amount. In contrast, $\partial^2 (G/RT)/(\partial\xi_k\,\partial\ln\xi_k) \approx 1$, so the gradient of $\mathcal{L}_\text{GEM}$ is not weighted by the amounts and the loss is well scaled for every sample.

    \section{Results and discussion}
    \label{sec:section4}
    
    In this section, we demonstrate the GEM-PINNs on the four test cases of \Cref{sec:section2}. Each surrogate is implemented in \suite{PyTorch Lightning} \cite{Falcon_PyTorch_Lightning_2019}, then compared with a \gls{dd} \gls{nn} that is kept as close as possible to its physics-informed counterpart (hidden layers, neurons, learning rate, optimizer, etc.). Both are evaluated against reference solutions generated with \suite{Reaktoro}, in terms of accuracy and computational efficiency. Training and evaluation of the networks are performed on an NVIDIA Quadro GV100 GPU, while the \suite{Reaktoro} reference solutions are computed on a 24-core (48-thread) AMD Ryzen Threadripper PRO 5965WX processor. We summarize the architectures, training setups, and hyperparameters in Appendix \ref{sec:appendix_c}.
    
    \subsection{Methane combustion}
    
    For the first case, we sample 50,000 points with Sobol sequences over the temperature and pressure ranges of \Cref{sec:case_combustion}, using 40,000 for training and 10,000 for validation. The GEM-PINN requires no reference equilibrium compositions, only the standard chemical potentials $\mu^\circ_i(T,P)$, while the \gls{dd} \gls{nn} is trained on the \suite{Reaktoro} compositions. Both networks have 3 hidden layers with 64 neurons each, SiLU activation functions, standardized inputs, and are trained for 1,600 epochs with the AdamW optimizer, so that they have the same number of trainable parameters.
    
    \begin{figure}
            \centering
            \includegraphics[width=\textwidth]{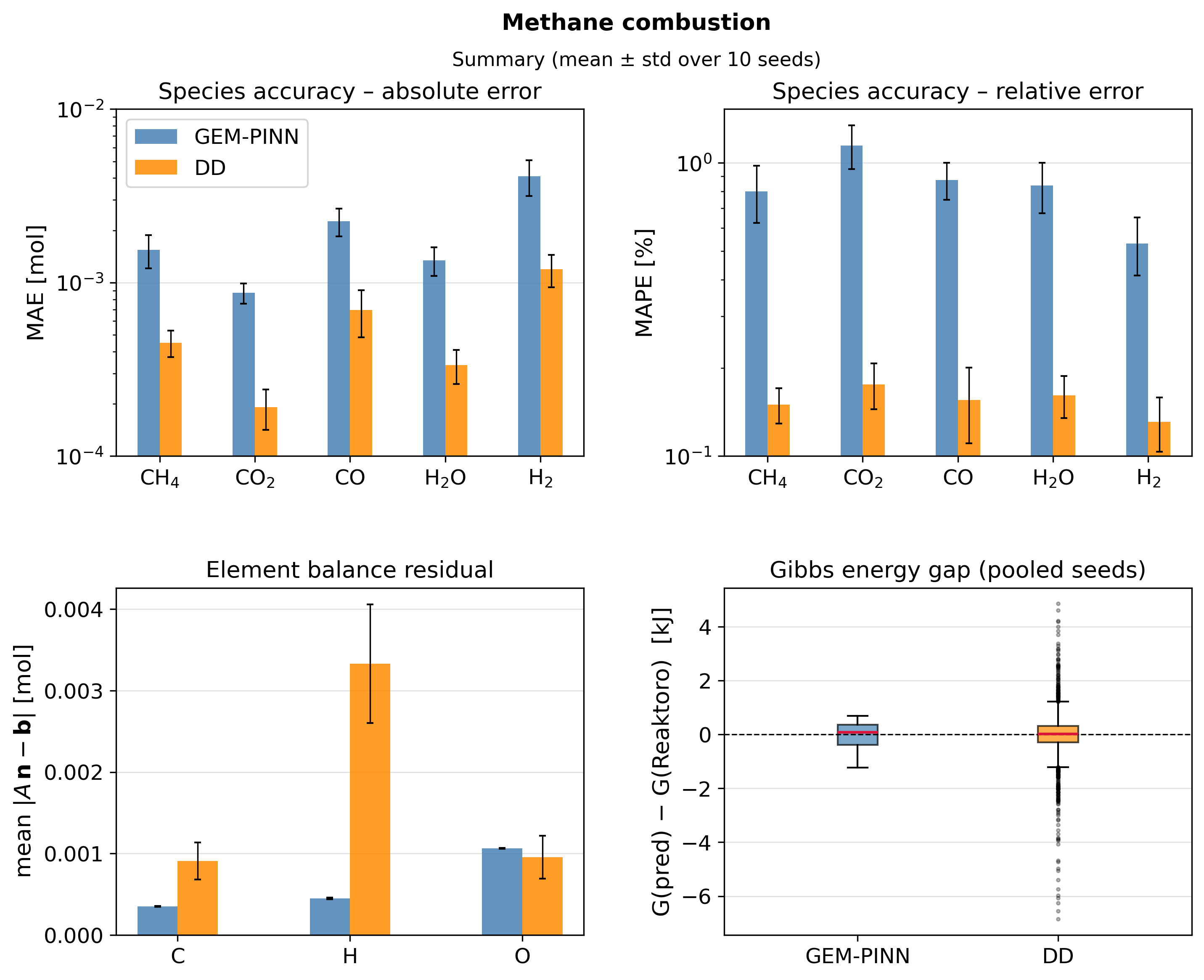}
            \caption{Prediction accuracy of the GEM-PINN (blue) against a \gls{dd} network (orange) for the methane combustion system. \acrshort{mae}, \acrshort{mape}, element-balance residual, and Gibbs energy gap are evaluated on 200 test points with \suite{Reaktoro} reference solutions.}
            \label{fig:methane_summary}
    \end{figure}
    
    \Cref{fig:methane_summary} compares the two networks on a test set of 200 points with \suite{Reaktoro} reference solutions. Each network is trained with 10 seeds, which change the weight initialization and the batch ordering, and we report the mean and standard deviation over the seeds. The first three panels show the \gls{mae}, the \gls{mape} (with the reference amount bounded below by \SI{1e-6}{\mol}), and the element-balance residual $|A\mathbf{n}-\mathbf{b}|$. The last panel shows the Gibbs energy gap $G(\mathbf{n};T,P)-G(\mathbf{n}_\text{ref};T,P)$ between the predicted and the reference composition. 
    
    We exclude \ch{O2} from the species comparison, since its equilibrium amount is zero to numerical precision (the GEM-PINN \gls{mae} is \SI{2.8e-12}{\mol}). On the remaining species, the \gls{dd} network is more accurate: its \gls{mape} is \SIrange{0.13}{0.18}{\percent}, which is 4--7 times lower than that of the GEM-PINN (\SIrange{0.53}{1.15}{\percent}), and its \gls{mae} ranges from \SI{1.9e-4}{\mol} (\ch{CO2}) to \SI{1.2e-3}{\mol} (\ch{H2}), against \num{8.7e-4} to \SI{4.1e-3}{\mol} (\ch{H2}) for the GEM-PINN. The GEM-PINN, in turn, satisfies the \ch{C} and \ch{H} balances better, with mean residuals of \SI{3.5e-4}{\mol} and \SI{4.5e-4}{\mol}, about 2.6 and 7 times lower than those of the \gls{dd} network. The Gibbs energy gap of the GEM-PINN is also confined to a much narrower interval, with extremes of $-1.2$ and \SI{+0.7}{\kilo\joule}, against $-6.9$ and \SI{+4.9}{\kilo\joule} for the \gls{dd} network. Overall, the \gls{dd} network predicts the individual species more accurately, while the GEM-PINN, trained without labelled data, better satisfies the \ch{C} and \ch{H} balances and avoids large deviations in the Gibbs energy. Over the seeds, the element residuals and Gibbs energy gap of the GEM-PINN are almost insensitive to weight initialization and batch ordering.
    
    \begin{figure}
            \centering
            \includegraphics[width=0.95\textwidth]{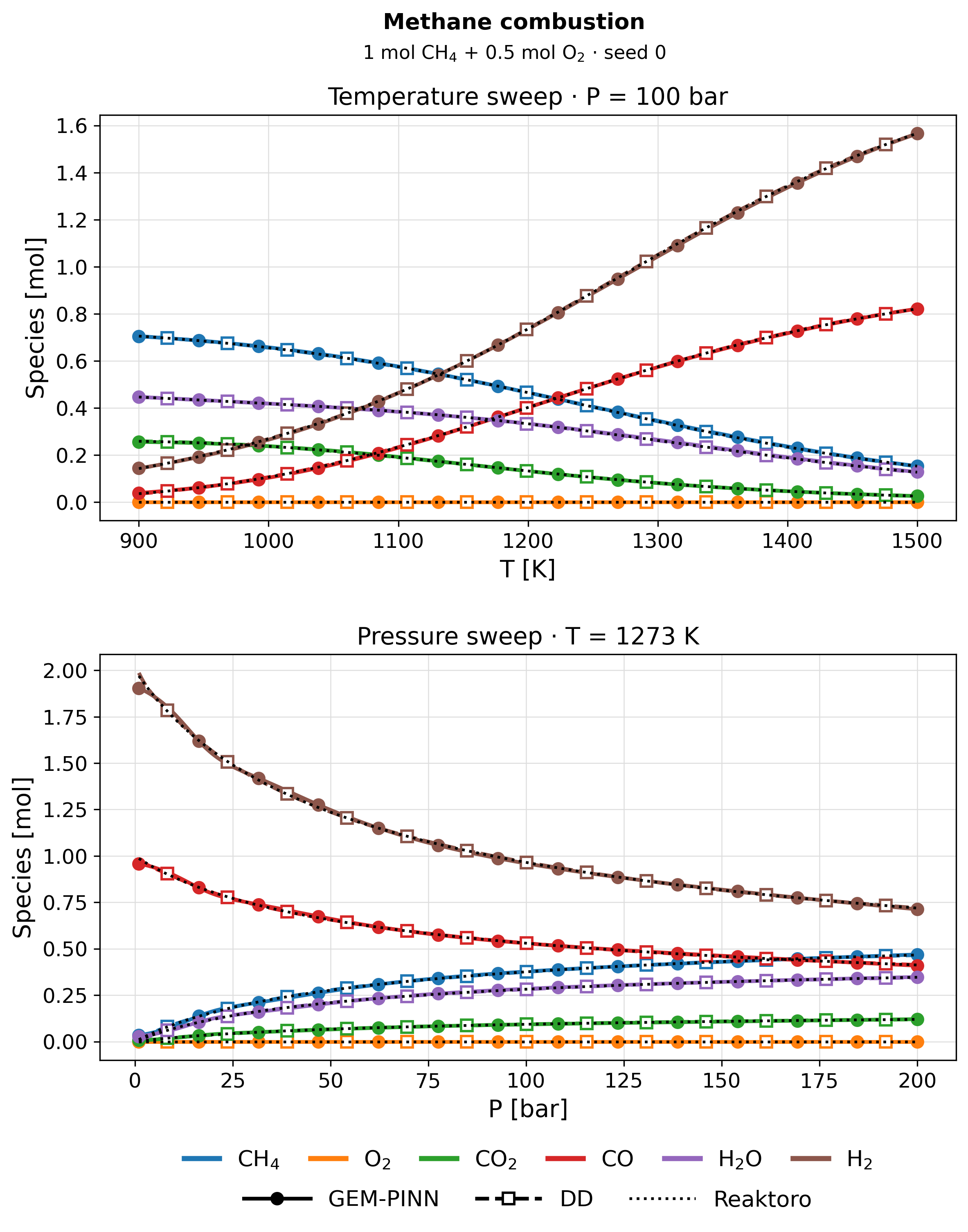}
            \caption{Temperature sweep at $P=\SI{100}{\bar}$ (top) and pressure sweep at $T=\SI{1273}{\kelvin}$ (bottom) of the equilibrium amounts for the methane combustion system. Dotted lines are the \suite{Reaktoro} solutions; circles denote the GEM-PINN predictions and squares denote the \gls{dd} network.}
            \label{fig:methane_sweep}
    \end{figure}
    
    \Cref{fig:methane_sweep} shows the equilibrium amounts of the six species along temperature and pressure sweeps across the training ranges, with the other variable fixed at $P=\SI{100}{\bar}$ and $T=\SI{1273}{\kelvin}$. Both surrogates follow the \suite{Reaktoro} solutions closely, consistent with the low errors on the test set. The largest deviations occur at the lower pressure bound, where the GEM-PINN reaches a relative error of about \SI{3}{\percent} on \ch{CO} and \ch{H2}. This is the edge of the training domain, and the equilibrium composition varies with $\ln P$, so it changes steeply near \SI{1}{\bar} when $P$ is sampled and normalized linearly. Sampling $P$ logarithmically would likely reduce this error.
    
    \begin{figure}
            \centering
            \includegraphics[width=\textwidth]{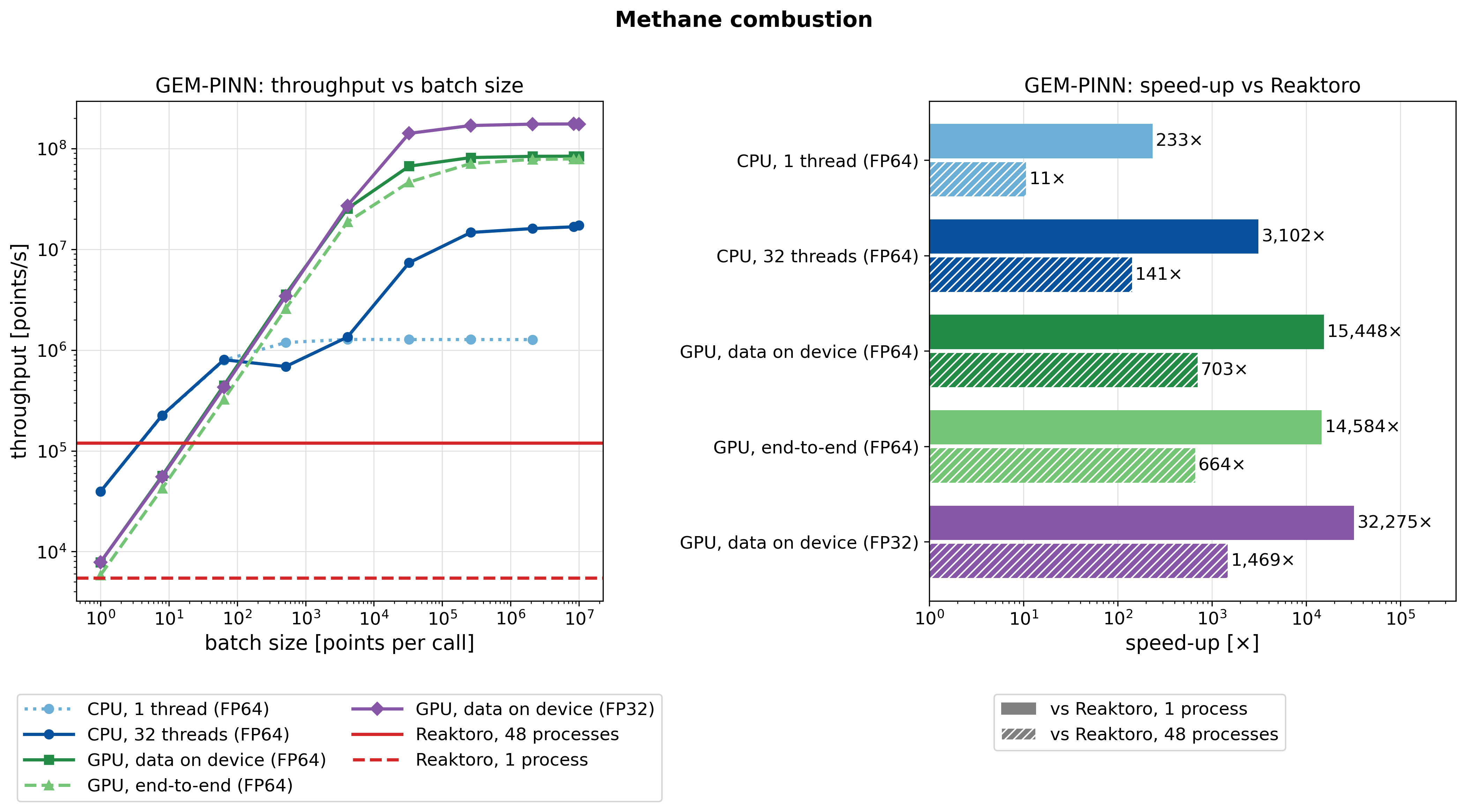}
            \caption{Computational efficiency of the GEM-PINN for methane combustion. Left: throughput, in equilibrium calculations per second, versus batch size. Right: speed-up with respect to \suite{Reaktoro}.}
            \label{fig:methane_performance}
    \end{figure}
    
    \Cref{fig:methane_performance} compares the performance of the GEM-PINN with \suite{Reaktoro}, run with a single process and with 48 parallel processes. The surrogate is evaluated on the CPU, with one thread and with multiple threads, and on the GPU, either with the data already on the device or including host--device transfers. All configurations use double precision (FP64), and we additionally test single precision (FP32) on the GPU. As expected, the throughput of the GEM-PINN increases with the batch size on both CPU and GPU, saturating at about $10^5$ points. Evaluating whole batches with vectorized operations, a small network is orders of magnitude faster than the original iterative solver: the single-precision GPU evaluation reaches a speed-up of \num{1,469} with respect to \suite{Reaktoro} on 48 processes, and the CPU evaluation still yields a speed-up of two orders of magnitude on 32 threads.
    
    \begin{table}[ht]
        \centering
        \caption{Training time for the methane combustion system (GPU). The dataset generation with \suite{Reaktoro} uses 4 parallel processes.}
        \label{tab:training_time_combustion}
        \begin{tabular}{lccc}
        \toprule
        \rowcolor{gray!20}
                                      & Epochs & Total time [s] & Time per epoch [s] \\
        \midrule
        Dataset generation (\suite{Reaktoro}) & ---    & 4.7            & --- \\
        \midrule
        Training, GEM-PINN                & 1600    & 702.4          & 0.439 \\
        Training, DD NN                   & 1600    & 397.3          & 0.248 \\
        \bottomrule
        \end{tabular}
    \end{table}
    
    \Cref{tab:training_time_combustion} reports the training times, with the GEM-PINN being about 1.8 times slower because of the Gibbs energy evaluation and the augmented Lagrangian term. Generating the dataset for the \gls{dd} network takes only \SI{4.7}{\second} on 4 parallel processes, which is negligible compared to training.
    
    \subsection{Steam reforming}
    
    For the second test case, we sample 10,000 points with Sobol sequences over the temperature, pressure and steam-to-carbon ranges of \Cref{sec:steam_reforming}, using 8,000 for training and 2,000 for validation. Both networks have 3 hidden layers with 64 neurons each, SiLU activation functions, standardized inputs, and are trained for 800 epochs with the AdamW optimizer. This time, the element balance is embedded in the GEM-PINN through the null-space parametrization.
    
    \begin{figure}
            \centering
            \includegraphics[width=\textwidth]{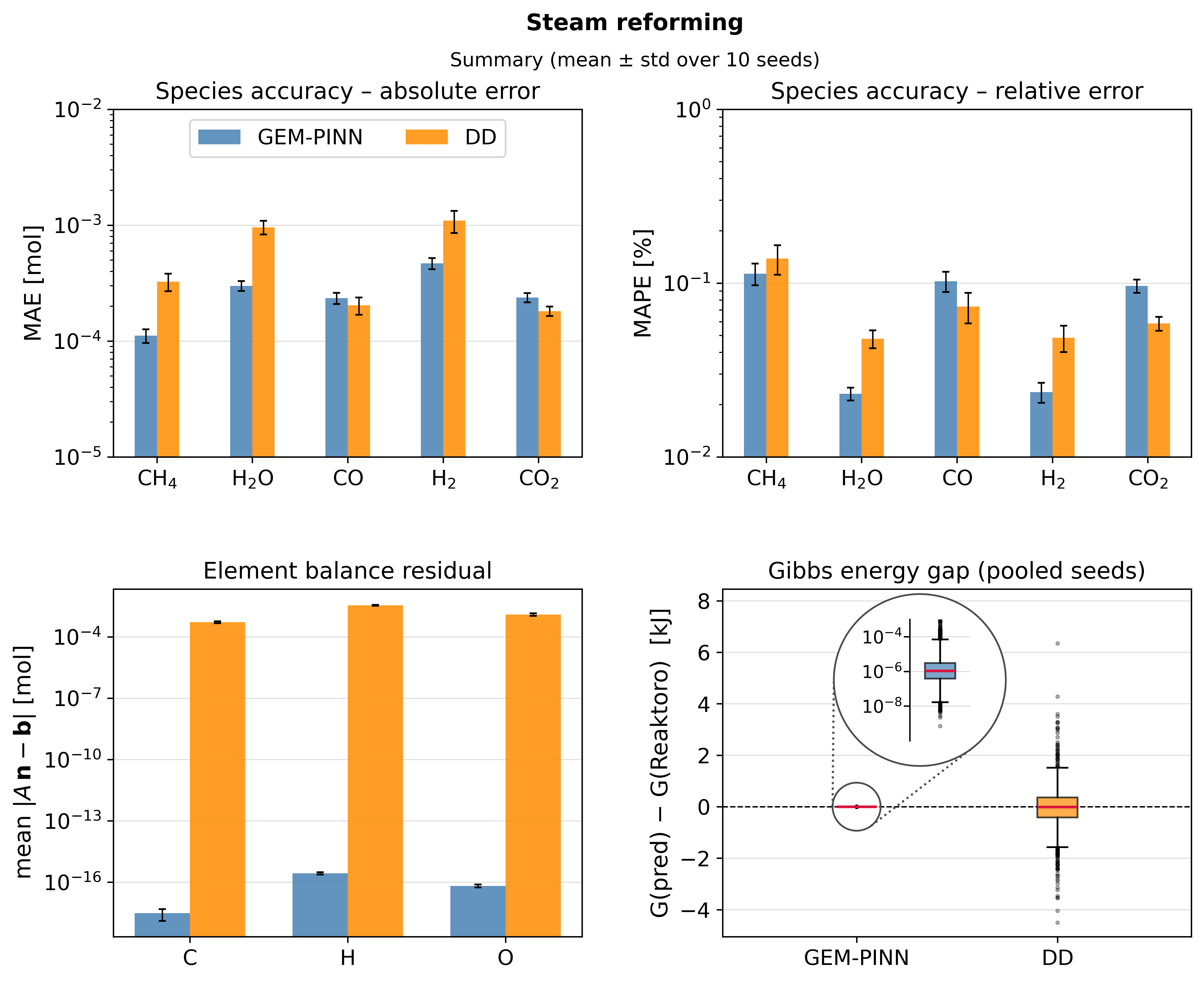}
            \caption{Prediction accuracy of the GEM-PINN (blue) against a \gls{dd} network (orange) for the steam reforming system. \acrshort{mae}, \acrshort{mape}, element-balance residual, and Gibbs energy gap are evaluated on 200 test points with \suite{Reaktoro} reference solutions.}
            \label{fig:steam_summary}
    \end{figure}
    
    As in the previous subsection, \Cref{fig:steam_summary} compares the two networks on a test set of 200 points with \suite{Reaktoro} reference solutions. The GEM-PINN has the lower \gls{mae}, with a mean over the five species of \SI{2.7e-4}{\mol} against \SI{5.5e-4}{\mol} for the \gls{dd} network, and is about 3 times more accurate on \ch{H2O}. In relative terms the two networks are comparable, with a mean \gls{mape} of 0.072\% for the GEM-PINN and 0.073\% for the \gls{dd} network. Since the null-space parametrization enforces the element balance exactly, the GEM-PINN satisfies it to machine precision, with mean residuals of \SI{3e-18}{\mol} for \ch{C}, \SI{2.7e-16}{\mol} for \ch{H}, and \SI{7e-17}{\mol} for \ch{O}, whereas the \gls{dd} network has residuals of \SI{5.2e-4}{\mol}, \SI{3.5e-3}{\mol}, and \SI{1.2e-3}{\mol}, similar to the previous test case. The same holds for the Gibbs energy gap. For the GEM-PINN it is practically zero, with a mean of \SI{1.2e-5}{\kilo\joule} and a pooled range from \num{7e-10} to \SI{9.9e-4}{\kilo\joule}. All its values are positive, as expected: predictions that satisfy the element balance and positivity cannot have a lower Gibbs energy than the true equilibrium. The \gls{dd} network, which violates the balance, produces negative values down to \SI{-4.5}{\kilo\joule}.
    
    \begin{figure}
            \centering
            \includegraphics[width=0.95\textwidth]{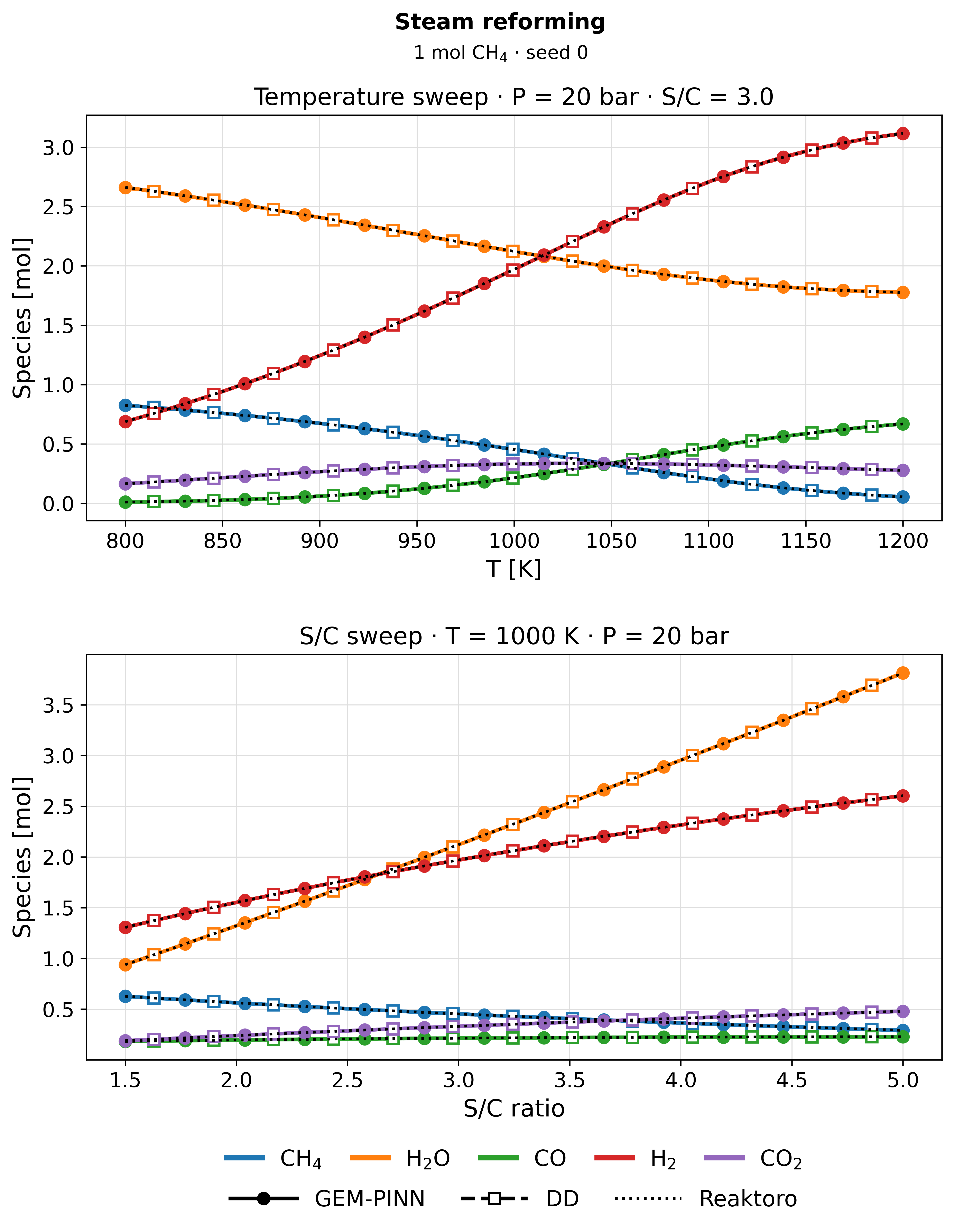}
            \caption{Temperature sweep at $P=\SI{20}{\bar}$ and $S/C=3$ (top) and steam-to-carbon ratio sweep at $T=\SI{1000}{\kelvin}$ and $P=\SI{20}{\bar}$ (bottom) of the equilibrium amounts for the steam reforming system. Dotted lines are the \suite{Reaktoro} solutions; circles denote the GEM-PINN predictions and squares the \gls{dd} network.}
            \label{fig:steam_sweep}
    \end{figure}
    
    \Cref{fig:steam_sweep} shows the equilibrium amounts of the five species along temperature and $S/C$ sweeps across the training ranges, for one trained network of each type. Consistent with the low errors on the test set, both networks follow the \suite{Reaktoro} solutions closely.
    
    \begin{figure}
            \centering
            \includegraphics[width=\textwidth]{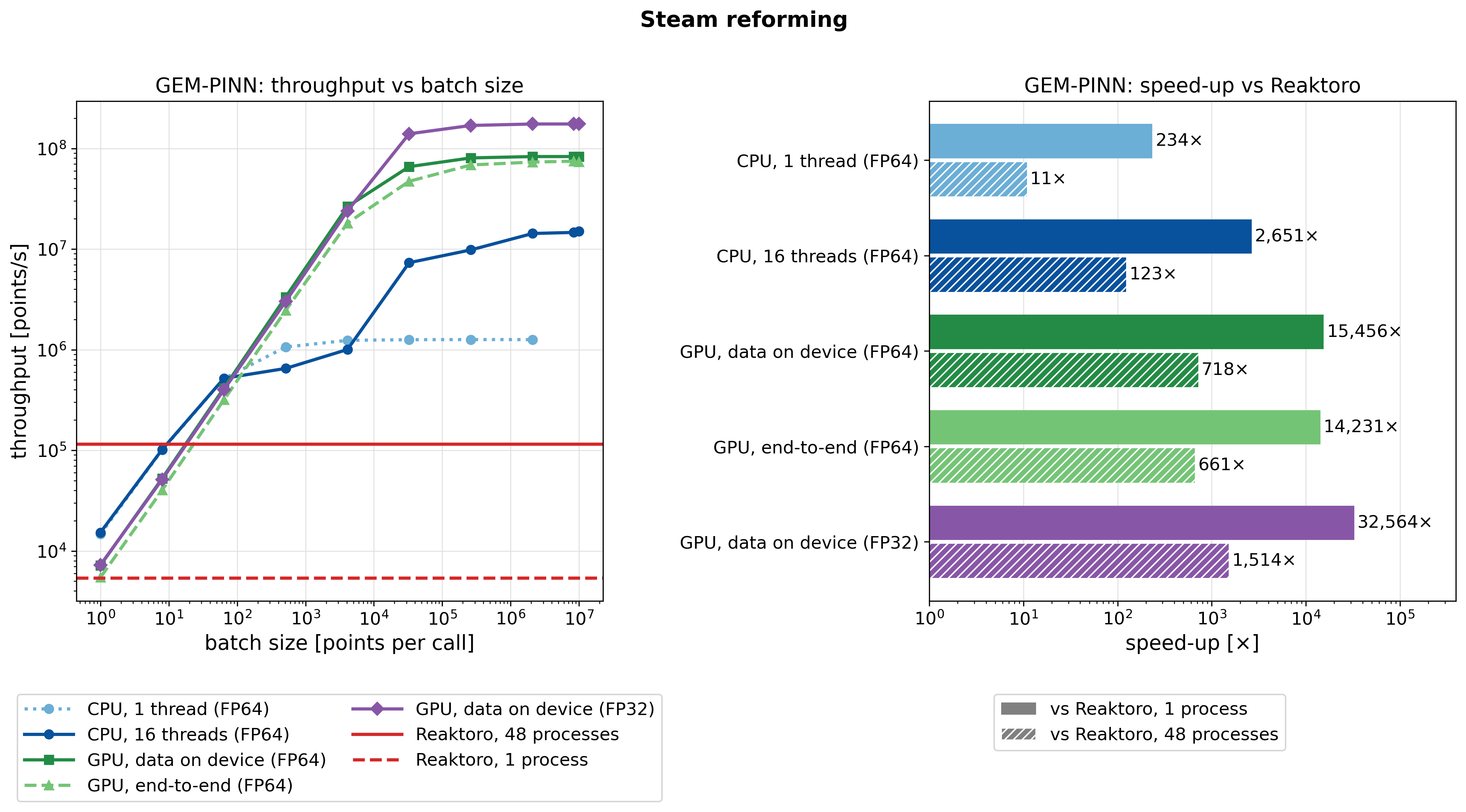}
            \caption{Computational efficiency of the GEM-PINN for steam reforming. Left: throughput, in equilibrium calculations per second, versus batch size. Right: speed-up with respect to \suite{Reaktoro}.}
            \label{fig:steam_performance}
    \end{figure}
    
    The speed-up of the GEM-PINN follows a similar trend as for the methane system (\Cref{fig:methane_performance}): a small network is again orders of magnitude faster than \suite{Reaktoro}, with the single-precision GPU evaluation reaching a speed-up of 1,514 with respect to 48 parallel processes.
    
    \begin{table}[ht]
        \centering
        \caption{Training time for the steam reforming system (GPU). The dataset generation with \suite{Reaktoro} uses 4 parallel processes.}
        \label{tab:training_time_steam}
        \begin{tabular}{lccc}
        \toprule
        \rowcolor{gray!20}
        Step                              & Epochs & Total time [s] & Time per epoch [s] \\
        \midrule
        Dataset generation (\suite{Reaktoro}) & ---    & 1.1            & --- \\
        \midrule
        Training, GEM-PINN                & 800    & 103.3           & 0.129 \\
        Training, DD NN                   & 800    & 54.7           & 0.068 \\
        \bottomrule
        \end{tabular}
    \end{table}
    
    \Cref{tab:training_time_steam} reports the training times. Both networks train in under a minute, with the GEM-PINN being about 2 times slower per epoch because of the Gibbs energy evaluation and the null-space reconstruction of the species. Generating the dataset with \suite{Reaktoro} takes only \SI{1.1}{\second}, which is negligible compared to training.
    
    \subsection{Steam reforming with solid carbon}
    
    For the third test case, we again sample 10,000 points with Sobol sequences over the temperature, pressure, and steam-to-carbon ranges of \Cref{sec:steam_reforming_graphite}, using 8,000 for training and 2,000 for validation. The $S/C$ values are stratified around the coke boundary, so that roughly half of the points contain solid carbon. Both networks have 3 hidden layers with 64 neurons each, SiLU activation functions, standardized inputs, and are trained for 1,600 epochs with the AdamW optimizer. In the GEM-PINN, the third reaction extent is obtained from the complementarity conditions instead of being a network output, so that the coke-free solution $\xi_3=0$ is represented exactly. To demonstrate the need for this formulation, we also consider a second variant, GEM-PINN$_\text{smooth}$, where $\xi_3$ is a third network output obtained through a sigmoid activation function, as for the gas extents.
    
    \begin{figure}
            \centering
            \includegraphics[width=\textwidth]{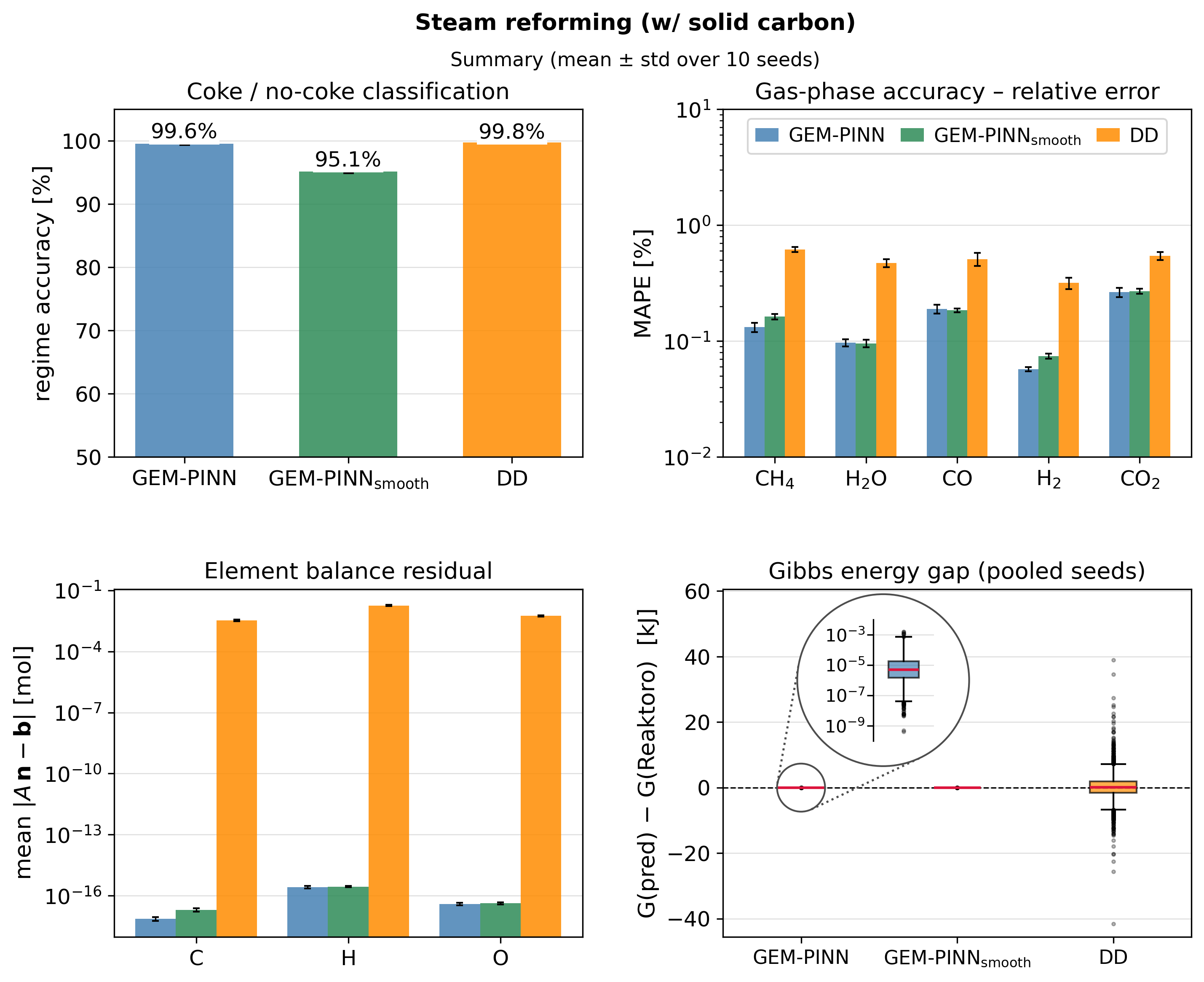}
            \caption{Prediction accuracy of the GEM-PINN (blue) against a \gls{dd} network (orange) for the steam reforming system with solid carbon. GEM-PINN$_\text{smooth}$, with a sigmoid activation for the solid carbon extent, is shown for comparison (green). Solid carbon phase identification, \acrshort{mape}, element-balance residual, and Gibbs energy gap are evaluated on 400 test points with \suite{Reaktoro} reference solutions.}
            \label{fig:coke_summary}
    \end{figure}
    
    \Cref{fig:coke_summary} compares the three networks on a test set of 400 points with \suite{Reaktoro} reference solutions. A prediction is flagged as containing solid carbon if the predicted amount exceeds \SI{1e-6}{\mol}. The \gls{dd} network has the highest classification accuracy, $99.8\%$, closely followed by the GEM-PINN with $99.6\%$, while GEM-PINN$_\text{smooth}$ reaches $95.1\%$. Of the 400 test points, 85 contain coke at equilibrium, and all three models identify all of them for every seed, so their errors are exclusively false positives. The lower accuracy of GEM-PINN$_\text{smooth}$ follows from its formulation: since $\xi_3=\sigma(\cdot)(1-\xi_1)>0$, it cannot represent the sharp disappearance of the solid phase and predicts small amounts of carbon where none exists.
    
    On the gas species, the GEM-PINN is more accurate than the \gls{dd} network on all five, with \gls{mape} between $0.06\%$ (\ch{H2}) and $0.26\%$ (\ch{CO2}). The mean over the five species is $0.15\%$, $3.3$ times lower than for the \gls{dd} network. As for the system without solid carbon, both GEM-PINN variants satisfy the element balance to machine precision, with mean residuals of the order of \SI{1e-17}{\mol} for \ch{C} and \ch{O} and \SI{3e-16}{\mol} for \ch{H}, since the balance is enforced by construction, whereas the \gls{dd} network shows mean residuals about 14 orders of magnitude larger. The Gibbs energy gap of the GEM-PINN is practically zero, with a mean of \SI{3e-5}{\kilo\joule}, and all gaps of both variants are positive, as expected for predictions that satisfy the element balance. The \gls{dd} network has a mean absolute gap of \SI{2.6}{\kilo\joule} and a pooled range from \SI{-41.5}{\kilo\joule} to \SI{+39.0}{\kilo\joule}; the gaps of both signs result from the violated element balance.
    
    \begin{figure}
            \centering
            \includegraphics[width=\textwidth]{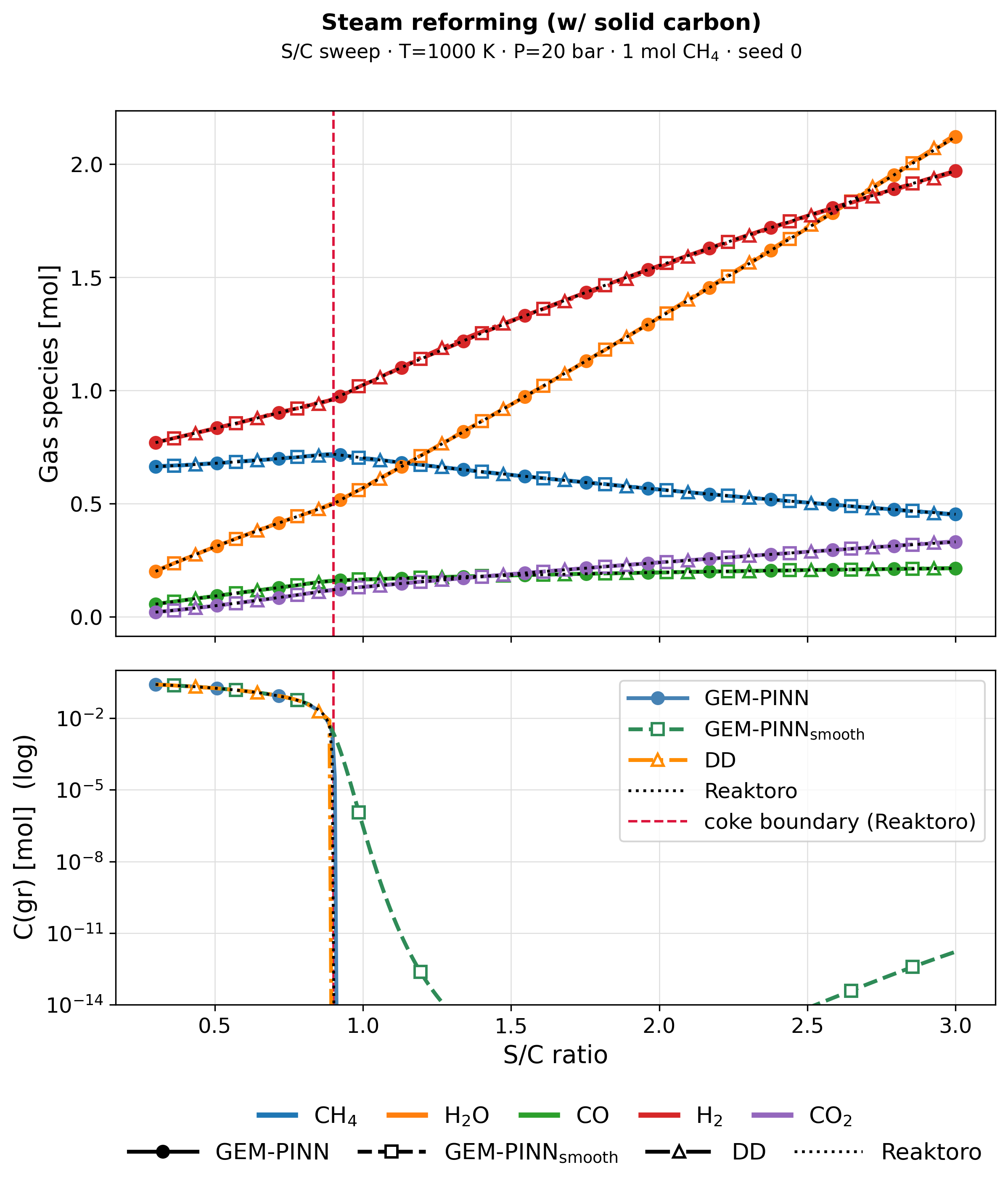}
            \caption{Steam-to-carbon ratio sweep at $T=\SI{1000}{\kelvin}$ and $P=\SI{20}{\bar}$ of the equilibrium amounts for the steam reforming system with solid carbon. Gaseous species (top) and solid carbon in logarithmic scale (bottom) are plotted, with the dashed line marking the coke boundary. Dotted lines are the \suite{Reaktoro} solutions; circles denote the GEM-PINN predictions, squares GEM-PINN$_\text{smooth}$, and triangles the \gls{dd} network.}
            \label{fig:coke_sweep}
    \end{figure}
    
    \Cref{fig:coke_sweep} shows the equilibrium amounts along the $S/C$ sweep across the training range, for each type of network. The three surrogates follow the \suite{Reaktoro} gas amounts closely (top). The solid carbon amount (bottom) is where they differ. GEM-PINN$_\text{smooth}$ cannot reach zero and keeps a small amount beyond the coke boundary, whereas the complementarity-derived extent allows the GEM-PINN to represent the disappearance of the solid exactly. The \gls{dd} network also reproduces the boundary: the presence of solid carbon is a simple classification pattern, with coke disappearing above a threshold $S/C$. The GEM-PINN, in contrast, obtains it from the physics alone, but, unlike the \gls{dd} network, with an exact element balance.
    
    \begin{figure}
            \centering
            \includegraphics[width=\textwidth]{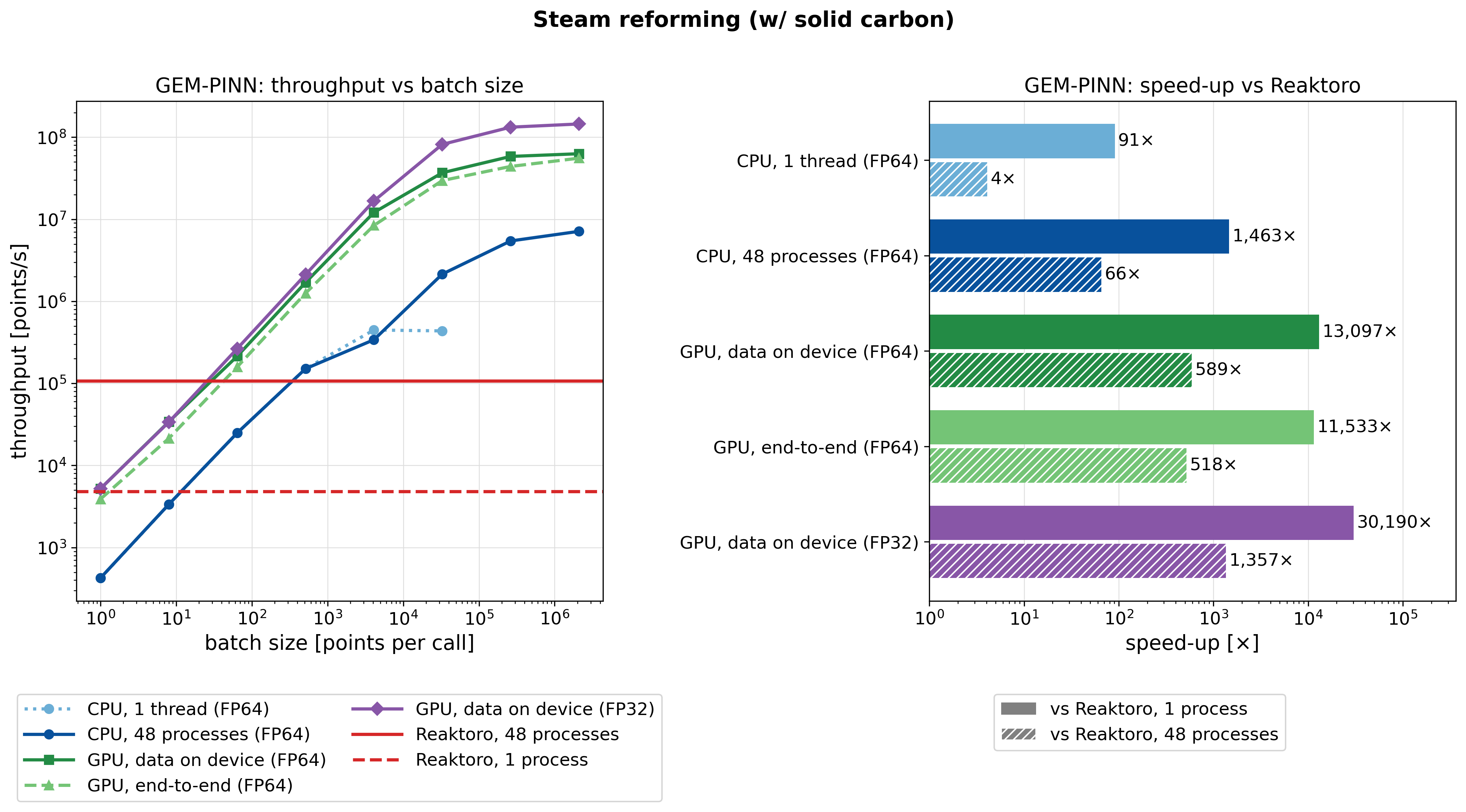}
            \caption{Computational efficiency of the GEM-PINN for steam reforming with solid carbon. Left: throughput, in equilibrium calculations per second, versus batch size. Right: speed-up with respect to \suite{Reaktoro}.}
            \label{fig:coke_performance}
    \end{figure}
    
    \Cref{fig:coke_performance} shows the throughput and speed-up of the GEM-PINN. The bisection layer for the solid carbon extent makes each evaluation more expensive than for the previous system (\Cref{fig:steam_performance}), reducing the maximum speed-up from 1,514 to 1,357. The GEM-PINN is nevertheless still orders of magnitude faster than 48 \suite{Reaktoro} parallel processes.
    
    \begin{table}[ht]
        \centering
        \caption{Training time for the steam reforming system with solid carbon (GPU). The dataset generation with \suite{Reaktoro} uses 4 parallel processes.}
        \label{tab:training_time_coke}
        \begin{tabular}{lccc}
        \toprule
        \rowcolor{gray!20}
        Step                                  & Epochs & Total time [s] & Time per epoch [s] \\
        \midrule
        Dataset generation (\suite{Reaktoro}) & ---    & 2.8            & --- \\
        \midrule
        Training, GEM-PINN                    & 1600    & 1183.0          & 0.739 \\
        Training, DD NN                       & 1600    & 198.5           & 0.124 \\
        \bottomrule
        \end{tabular}
    \end{table}
    
    \Cref{tab:training_time_coke} reports the training times. Because of the complementarity solve for the solid carbon at every step, the GEM-PINN is about 6 times slower per epoch than the \gls{dd} network and is trained in about three minutes.
    
    \subsection{\ch{CO2} injection into brine with calcite dissolution}
    
    In the final test case, we sample 50,000 points with Sobol sequences over the temperature, pressure, brine molality, and initial \ch{CO2} and calcite amounts of \Cref{sec:co2_brine}, balanced across the four phase assemblages, using 40,000 for training and 10,000 for validation. Both networks have 3 hidden layers with 64 neurons each, SiLU activation functions, standardized inputs, and are trained for 1,600 epochs with the AdamW optimizer. In the GEM-PINN, the amounts of the trace species are predicted in log space, the extents of the two pure phases are obtained from the complementarity conditions, and the element and charge balances are satisfied by construction through the null-space parametrization. The \gls{dd} network predicts the phase presence with dedicated classification heads.
    
    \begin{figure}
            \centering
            \includegraphics[width=\textwidth]{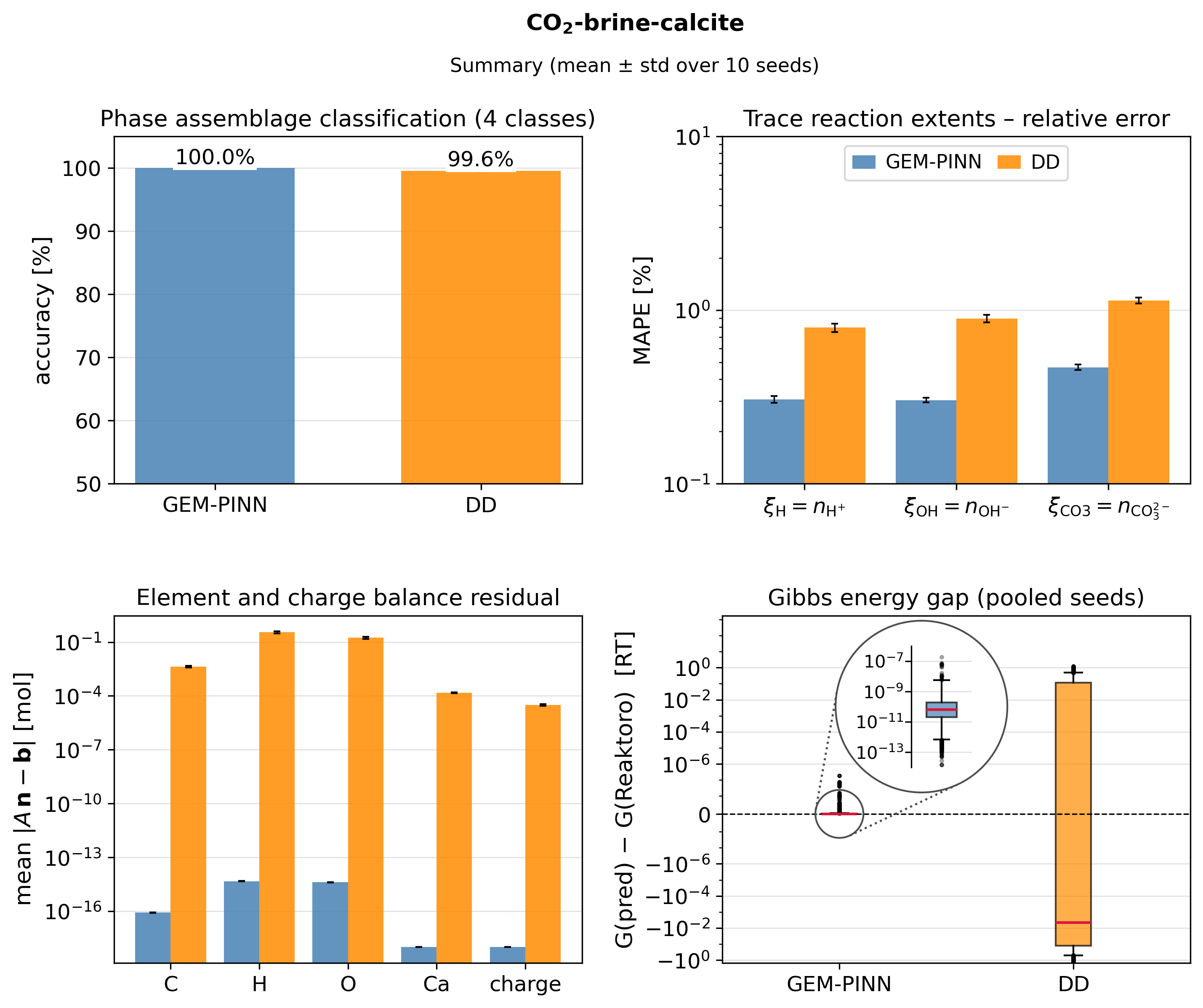}
            \caption{Prediction accuracy of the GEM-PINN (blue) against a \gls{dd} network (orange) for the \ch{CO2}--brine--calcite system. Phase identification, errors on the trace species (in orders of magnitude) and on the remaining aqueous species (\acrshort{mape}), element- and charge-balance residuals, and Gibbs energy gap $G/RT$ are evaluated on 1,000 uniformly sampled test points with \suite{Reaktoro} reference solutions.}
            \label{fig:carb_summary}
    \end{figure}
    
    \Cref{fig:carb_summary} compares the two networks on a test set of 1,000 points with \suite{Reaktoro} reference solutions. The GEM-PINN identifies the correct phase assemblage (presence or absence of calcite and of the \ch{CO2} fluid) at all test points for all ten seeds, achieving 100\% accuracy. The \gls{dd} network reaches $99.6\pm0.1\%$, misclassifying 4.2 points on average, mostly missed calcite (3.1 points), followed by missed fluid (1.0) and falsely predicted fluid (0.1). The GEM-PINN is also about 2.5 to 3 times more accurate on the three trace species, with a \gls{mape} of 0.31\% for \ch{H+}, 0.30\% for \ch{OH-}, and 0.47\% for \ch{CO3^2-}, against 0.79\%, 0.89\%, and 1.13\% for the \gls{dd} network.
    
    With the null-space formulation, the GEM-PINN satisfies the element and charge balances to machine precision. Its mean residuals are below \SI{5e-15}{\mol}, the largest being those of \ch{H} and \ch{O}, which only reflect their large amounts per \si{\kg} of water: relative to the inventory of each element, all residuals are of the order of $10^{-16}$ or below. The \gls{dd} network has mean residuals between \SI{3e-5}{\mol} (charge) and \SI{0.35}{\mol} (\ch{H}), about fourteen orders of magnitude larger. The Gibbs energy gap, in units of $RT$, is practically zero for the GEM-PINN, with a mean of \num{2.8e-10} and a pooled maximum of \num{1.9e-7}. Its values are positive, as expected for predictions that satisfy the balances, except for 10 of the \num{10000} predictions, which fall below zero by less than \num{1e-12}, i.e., at the level of numerical precision. The \gls{dd} network has a mean absolute gap of \num{0.16}, with a pooled range from \num{-1.35} to \num{+1.19} and about 51\% negative values, which result from violating the balances and not from finding lower-energy compositions.
    
    \begin{figure}
            \centering
            \includegraphics[width=\textwidth]{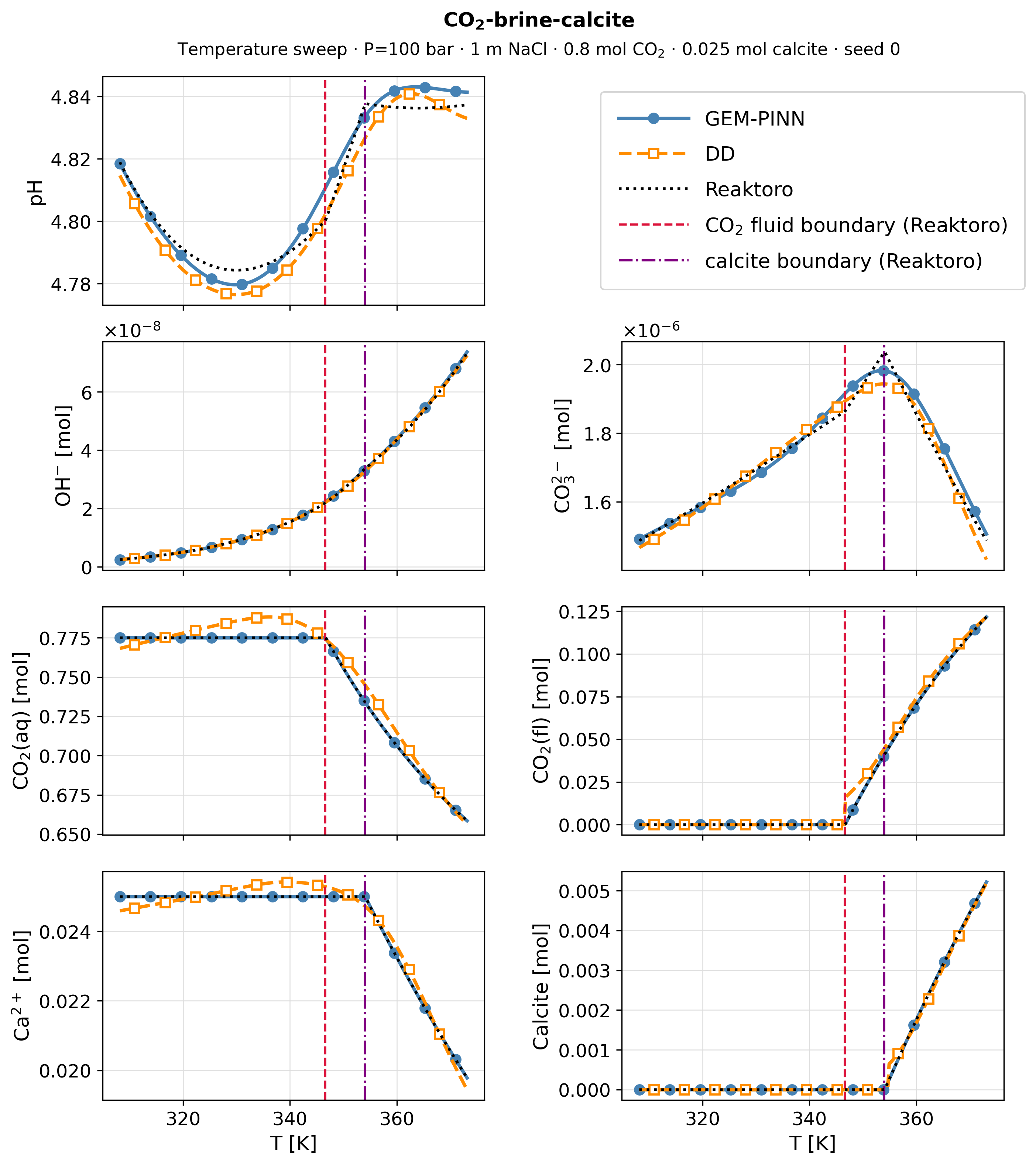}
            \caption{Temperature sweep at $P=\SI{100}{\bar}$ for the \ch{CO2}--brine--calcite system, with \SI{1}{\mol\per\kg} \ch{NaCl}, \SI{0.8}{\mol} \ch{CO2}, and \SI{0.025}{\mol} calcite per \si{\kg} of water. The pH and the equilibrium amounts of \ch{OH-}, \ch{CO3^2-}, dissolved \ch{CO2}, \ch{Ca^2+}, \ch{CO2} fluid, and calcite are shown. Dotted lines are the \suite{Reaktoro} solutions; circles denote the GEM-PINN predictions and squares the \gls{dd} network. Red and purple vertical lines mark the appearance of the \ch{CO2} fluid and of calcite, respectively.}
            \label{fig:carb_sweep}
    \end{figure}
    
    \Cref{fig:carb_sweep} shows the pH and the equilibrium amounts along a temperature sweep, for one trained network of each type. In this range, the system crosses both phase boundaries: the \ch{CO2} fluid appears at about \SI{347}{\kelvin} and calcite re-precipitates at about \SI{354}{\kelvin}, producing kinks in the species amounts. The GEM-PINN follows the \suite{Reaktoro} solutions closely across both boundaries, since the appearance of each pure phase is decided by the complementarity conditions and not learned from data. Its largest deviations are in the trace species and the pH, with errors of up to \SI{3.2}{\percent} for \ch{CO3^2-}, \SI{2.4}{\percent} for \ch{H+} and \ch{OH-}, and \num{0.010} in pH. These quantities follow from the smooth network outputs, which slightly round off their kinks. The \gls{dd} network reproduces the phase transitions less accurately. Since the presence of each pure phase is set by a classification head, the \ch{CO2} fluid jumps from zero to \SI{0.016}{\mol} at its boundary, whereas the reference amount grows continuously from zero. In addition, the kinks in \ch{CO2(aq)} and \ch{Ca^2+} are smoothed out, with errors of up to about \SI{1.7}{\percent}.
    
    \begin{figure}
            \centering
            \includegraphics[width=\textwidth]{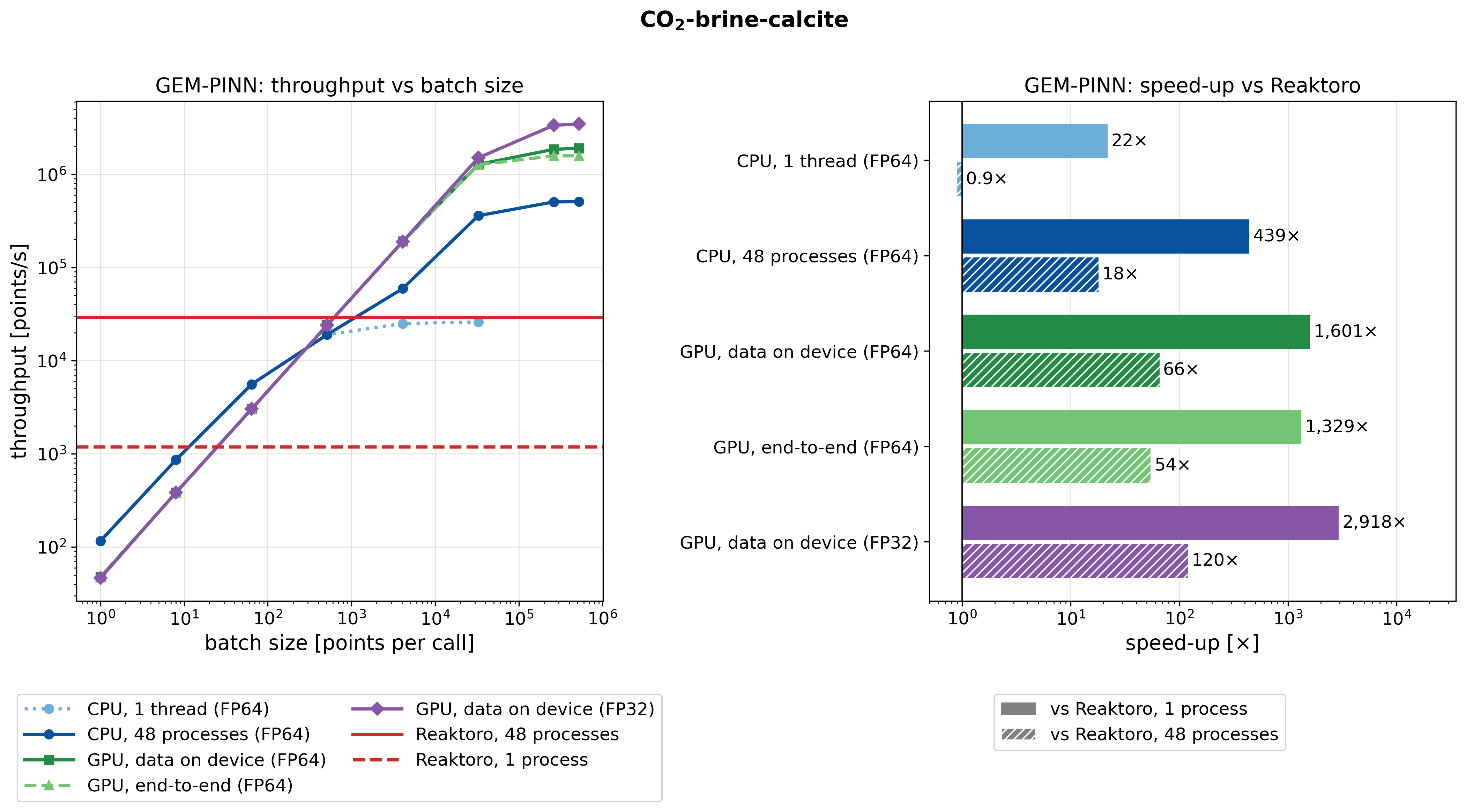}
            \caption{Computational efficiency of the GEM-PINN for \ch{CO2}--brine--calcite. Left: throughput, in equilibrium calculations per second, versus batch size. Right: speed-up with respect to \suite{Reaktoro}.}
            \label{fig:carb_performance}
    \end{figure}
    
    The throughput and speed-up of the GEM-PINN are shown in \Cref{fig:carb_performance}. This is the most demanding of the four test cases: the speed-ups with respect to \suite{Reaktoro} on 48 processes drop to 33 on the multithreaded CPU and 319 on the single-precision GPU. Unlike in the previous systems, the evaluation is dominated not by the network but by the complementarity solve, whose Newton iterations require the chemical potentials from the Pitzer activity model. Even so, the GEM-PINN remains one to two orders of magnitude faster.
    
    \begin{table}[ht]
        \centering
        \caption{Training time for the \ch{CO2}--brine--calcite system (GPU). The dataset generation with \suite{Reaktoro} uses 8 parallel processes.}
        \label{tab:training_time_carb}
        \begin{tabular}{lccc}
        \toprule
        \rowcolor{gray!20}
        Step                                  & Epochs & Total time [s] & Time per epoch [s] \\
        \midrule
        Dataset generation (\suite{Reaktoro}) & ---    & 32.6           & --- \\
        \midrule
        Training, GEM-PINN                    & 1600    & 21711.1         & 13.569 \\
        Training, DD NN                       & 1600    & 1392.3          & 0.870 \\
        \bottomrule
        \end{tabular}
    \end{table}
    
    \Cref{tab:training_time_carb} reports the training times. Training the GEM-PINN takes about 6 hours, around 15 times longer per epoch than the \gls{dd} network, since every step requires the complementarity solve with the Pitzer chemical potentials on top of the backward pass. This is the most expensive training of the four test cases, although it is still manageable and incurred only once. Generating the dataset with \suite{Reaktoro} takes \SI{32.6}{\second}, which is small compared with the training time of both networks.
    
    \subsection{Discussion}
    
    Having analyzed the GEM-PINNs on four different chemical systems, we highlight the following findings.
    
    \textbf{Species accuracy:} The GEM-PINNs predict the species amounts accurately in all cases, without any labelled data: even with the augmented Lagrangian formulation for methane combustion, the mean relative errors do not exceed \SI{1.15}{\percent}. The null-space parametrization improves the accuracy further, to the point that the GEM-PINNs now match or outperform the \gls{dd} networks. They are comparable for steam reforming (mean \gls{mape} of 0.072\% against 0.073\%, with a lower \gls{mae} for the GEM-PINN), 3.3 times more accurate on the gas species in the presence of solid carbon (0.15\% on average), and about 2.5 times more accurate on the trace species of the \ch{CO2}--brine--calcite system (0.30--0.47\%). The null-space parametrization has two advantages: it removes the element-balance penalty from the loss function, and it reduces the dimensionality of the problem to the reaction extents, both of which probably contribute to the improvement.
    
    \textbf{Physical consistency:} The GEM-PINNs are more consistent with the governing equations than the \gls{dd} networks in all cases. For methane combustion, the augmented Lagrangian reduces the element-balance residuals by a factor of 2--7 with respect to the \gls{dd} network and narrows the Gibbs energy gap. With the null-space parametrization, the balances are satisfied to machine precision by construction, 13--15 orders of magnitude below the \gls{dd} residuals. The Gibbs energy gap becomes practically zero and always non-negative, since feasible predictions cannot have a lower Gibbs energy than the equilibrium, whereas the \gls{dd} gaps take both signs as a result of the balance violations.
    
    \textbf{Phase identification:} By deriving the appearance and disappearance of pure phases from complementarity conditions, the GEM-PINNs identify the phase assemblage accurately without any labelled data, with \SI{99.6}{\percent} accuracy for solid carbon (and no missed coke point) and \SI{100}{\percent} for the \ch{CO2}--brine--calcite system, comparable to or better than the \gls{dd} networks (\SI{99.8}{\percent} and \SI{99.6}{\percent}, respectively).
    
    \textbf{Inference speed:} The GEM-PINNs are orders of magnitude faster than \suite{Reaktoro}, with speed-ups with respect to 48 parallel processes of 1,469, 1,514, and 1,357 for the first three systems on a single-precision GPU. The speed-up drops to 319 for the \ch{CO2}--brine--calcite system, because the complementarity solve requires the Pitzer chemical potentials at every Newton iteration.
    
    \textbf{Training time:} Training time increases with respect to \gls{dd} networks, since evaluating the Gibbs energy is more expensive than a mean squared error on data. The increase is small for methane combustion and steam reforming (about 1.8 and 2 times per epoch) and larger when the complementarity solve is needed, reaching about 6 times for solid carbon and 15 times for the \ch{CO2}--brine--calcite system (about 6 hours), where it involves the Pitzer chemical potentials.
    
    We can therefore conclude that, coupled with the null-space formulation, GEM-PINNs are promising surrogate models for chemical equilibrium calculations. They match or outperform purely \gls{dd} networks in species accuracy and phase identification without any labelled data and, unlike them, always return physically admissible compositions: the element and charge balances hold to machine precision and the predictions do not fall below the equilibrium Gibbs energy. Once trained, they are also orders of magnitude faster than a conventional equilibrium solver.
    
    The main downsides, a longer training time and a smaller speed-up for complex thermodynamic models, are directly related to the cost of evaluating the Gibbs energy and, for several phases, of the complementarity solve. For the most complex system, the GEM-PINN trains about 15 times slower per epoch than its \gls{dd} counterpart. We underline, however, that preparing the surrogate is a one-time cost, which pays off through the faster inference: the \ch{CO2}--brine--calcite GEM-PINN is still \num{319} times faster than the classical parallel solver.
    
    Additional complexity also lies in the implementation. Besides deriving the null-space parametrization and the complementarity conditions for each system, the activity model must be re-implemented in a differentiable framework. Switching to another model, for instance Debye--Hückel in the last test case, would require repeating this step, whereas a \gls{dd} network would remain unchanged as long as a chemical solver can generate the data.

    \section{Conclusions}
    \label{sec:section5}
    
    We introduced GEM-PINNs, physics-informed neural networks as surrogate models for chemical equilibrium problems based on \gls{gem}. Contrary to \gls{dd} formulations, GEM-PINNs map temperature, pressure, and feed to the equilibrium composition without any equilibrium data. We present two approaches to enforce element balance: a penalty term with an augmented Lagrangian formulation and a null-space parametrization of the reaction extents, which satisfies the balance by construction. For multiphase systems, the amounts of pure phases are obtained from the complementarity conditions of the optimality system. With the null-space formulation, the GEM-PINNs satisfy the element balance to machine precision, show Gibbs energy gaps that are practically zero and never negative, and match or outperform the species accuracy and phase identification of \gls{dd} networks. Once trained, they are up to three orders of magnitude faster than \suite{Reaktoro} on 48 parallel processes. These benefits come at the cost of longer training, up to 15 times slower per epoch.
    
    The exact element balance is particularly relevant for coupling with flow solvers, where conservation errors can accumulate over time steps. Future research should investigate the error propagation of GEM-PINNs in full numerical simulations, such as the reactive transport applications in \cite{laloy_speeding_2022}.
    
    Several directions can further improve the GEM-PINNs. The null-space basis, the feasible set, and the complementarity solve are derived by hand for each system, and automating their construction from the formula matrix would allow extending the formulation to larger systems with more species and phases. The cost of the complementarity solve with complex activity models, and the effort of re-implementing them, motivate investigating and reusing existing differentiable thermodynamic libraries, e.g., in \suite{JAX} or \suite{PyTorch}, as well as further thermodynamic models.

    \appendix
    \makeatletter
    \renewcommand{\@seccntformat}[1]{Appendix \csname the#1\endcsname\quad}
    \makeatother
    \section{Derivation of the complementarity-based carbon extent}
    \label{sec:appendix_a}
    
    Let us fix the first two reaction extents $(\xi_1, \xi_2)$ and leave $\xi_3$ free. With the null-space formulation (\Cref{eq:null_space_solution}), the species vector becomes
    \begin{equation}
        \mathbf{n}(\xi_3) = \mathbf{n}_p + \mathbf{z}_1\xi_1 + \mathbf{z}_2\xi_2 + \mathbf{z}_3\xi_3 = \mathbf{c} + \mathbf{z}_3\xi_3,
    \end{equation}
    where $\mathbf{z}_k$ denotes the $k$-th column of the null-space basis matrix. Therefore, since the element balance holds by construction, the minimization problem in \Cref{eq:gibbs} can be rewritten as
    \begin{equation}
        \min_{\xi_3} G(\mathbf{c} + \mathbf{z}_3\xi_3), \quad \textnormal{subject to} \quad \mathbf{c} + \mathbf{z}_3\xi_3 \geq \mathbf{0},
        \label{eq:gibbs_reaction_extent}
    \end{equation}
    yielding the Lagrangian function
    \begin{equation}
        \Lambda(\xi_3, \boldsymbol{\eta}) = G(\mathbf{c} + \mathbf{z}_3\xi_3) - \boldsymbol{\eta}^\top(\mathbf{c} + \mathbf{z}_3\xi_3)
    \end{equation}
    and the \gls{kkt} conditions
    \begin{equation}
        \begin{split}
            \frac{\partial\Lambda}{\partial\xi_3} = \mathbf{z}_3^\top[\nabla_\mathbf{n}G(\mathbf{n}) - \boldsymbol{\eta}] = \mathbf{z}_3^\top[\boldsymbol{\mu} - \boldsymbol{\eta}] &= 0 \\
            \mathbf{c} + \mathbf{z}_3\xi_3 &\geq \mathbf{0} \\
            \boldsymbol{\eta} &\geq \mathbf{0} \\
            \eta_i n_i &= 0, \quad i=1,\dots,N.
        \end{split}
        \label{eq:kkt_reaction_extent}
    \end{equation}
    With the species ordered as ($\ch{CH4}$, $\ch{H2O}$, $\ch{CO}$, $\ch{H2}$, $\ch{CO2}$, $\ch{C(s)}$) and the third basis vector $\mathbf{z}_3 = (-1, 0, 0, 2, 0, 1)^\top$, only the three species $\ch{CH4}$, $\ch{H2}$ and $\ch{C(s)}$ depend on $\xi_3$. The stationarity condition in \Cref{eq:kkt_reaction_extent} then gives
    \begin{equation}
        \mathbf{z}_3^\top[\boldsymbol{\mu} - \boldsymbol{\eta}] = -(\mu_{\ch{CH4}} - \eta_{\ch{CH4}}) + 2(\mu_{\ch{H2}} - \eta_{\ch{H2}}) + (\mu_{\ch{C(s)}} - \eta_{\ch{C(s)}}) = 0.
    \end{equation}
    The gas amounts $n_{\ch{H2}} = 3\xi_1 + \xi_2 + 2\xi_3$ and $n_{\ch{CH4}} = 1-\xi_1-\xi_3 $ are strictly positive at the minimizer, so $\eta_{\ch{CH4}} = \eta_{\ch{H2}} = 0$ by complementarity. Only the solid, whose chemical potential is finite since $a_{\ch{C(s)}}=1$, can have a nonzero multiplier. Since $n_{\ch{C(s)}} = \xi_3$ and $\mathbf{z}_3^\top\boldsymbol{\mu} = \sum_i (\partial n_i/\partial\xi_3)\,\mu_i = \partial G/\partial\xi_3$, the conditions reduce to
    \begin{equation}
        \frac{\partial G}{\partial\xi_3} = \eta_{\ch{C(s)}} \ge 0, \qquad \xi_3 \ge 0, \qquad \xi_3\,\frac{\partial G}{\partial\xi_3} = 0,
    \end{equation}
    which is \Cref{eq:complementarity}.
    
    With $y_i = n_i/n_\text{gas}$, where $n_\text{gas} = \sum_{g\in\mathcal{G}} n_g$ is the total gas amount,
    \begin{equation}
        \frac{\partial G}{\partial\xi_3} = -\mu^0_{\ch{CH4}} + 2\mu^0_{\ch{H2}} + \mu^0_{\ch{C(s)}} + RT\ln\!\left(\frac{n_{\ch{H2}}^2\,P/P^0}{n_\text{gas}\,n_{\ch{CH4}}}\right),
    \end{equation}
    and since $\mathrm{d}n_{\ch{H2}}/\mathrm{d}\xi_3 = 2$, $\mathrm{d}n_\text{gas}/\mathrm{d}\xi_3 = 1$ and $\mathrm{d}n_{\ch{CH4}}/\mathrm{d}\xi_3 = -1$,
    \begin{equation}
        \frac{\partial^2 G}{\partial\xi_3^2} = RT\left(\frac{4}{n_{\ch{H2}}} - \frac{1}{n_\text{gas}} + \frac{1}{n_{\ch{CH4}}}\right) > 0,
    \end{equation}
    because $n_\text{gas} \ge n_{\ch{H2}}$. Hence $G$ is strictly convex in $\xi_3$, the \gls{kkt} conditions are sufficient, and the solution is unique. Moreover, $\partial G/\partial\xi_3 \to +\infty$ as $n_{\ch{CH4}}\to 0$ ($\xi_3 \to 1-\xi_1$), so $n_{\ch{CH4}} > 0$ at the minimizer, the upper bound $\xi_3 \le 1-\xi_1$ is never active, and the root is bracketed in $(0, 1-\xi_1)$. Finally, $n_{\ch{H2}} = 3\xi_1 + \xi_2 + 2\xi_3 > 0$ for $\xi_1 > 0$, which holds because the sigmoid keeps $\xi_1$ strictly positive.

    \section{Derivation of the complementarity conditions for the \ch{CO2}--brine--calcite system}
    \label{sec:appendix_b}
    
    Let us fix the three trace extents $(\xi_1,\xi_2,\xi_3)$ and leave $(\xi_4,\xi_5)$ free. With the null-space formulation, the species vector becomes
    \begin{equation}
        \mathbf{n}(\xi_4,\xi_5) = \mathbf{n}_p + \mathbf{z}_1\xi_1 + \mathbf{z}_2\xi_2 + \mathbf{z}_3\xi_3 + \mathbf{z}_4\xi_4 + \mathbf{z}_5\xi_5 = \mathbf{c} + \mathbf{z}_4\xi_4 + \mathbf{z}_5\xi_5,
    \end{equation}
    where $\mathbf{z}_k$ denotes the $k$-th column of $Z$. With the species ordered as in $Z$ (\ch{H2O}, \ch{H+}, \ch{OH-}, \ch{CO2(aq)}, \ch{HCO3-}, \ch{CO3^2-}, \ch{Ca^2+}, \ch{Na+}, \ch{Cl-}, \ch{CO2(g)}, calcite),
    \begin{equation}
        \mathbf{z}_4 = (-1,0,0,-1,2,0,1,0,0,0,-1)^\top, \qquad \mathbf{z}_5 = (0,0,0,-1,0,0,0,0,0,1,0)^\top.
    \end{equation}
    Since the element and charge balances hold by construction, the minimization problem of \Cref{eq:gibbs} reduces to
    \begin{equation}
        \min_{\xi_4,\xi_5} G(\mathbf{c} + \mathbf{z}_4\xi_4 + \mathbf{z}_5\xi_5), \quad \textnormal{subject to} \quad \mathbf{c} + \mathbf{z}_4\xi_4 + \mathbf{z}_5\xi_5 \geq \mathbf{0},
    \end{equation}
    with the Lagrangian
    \begin{equation}
        \Lambda(\xi_4,\xi_5,\boldsymbol{\eta}) = G(\mathbf{n}) - \boldsymbol{\eta}^\top\mathbf{n}
    \end{equation}
    and the \gls{kkt} conditions
    \begin{equation}
        \begin{split}
            \frac{\partial\Lambda}{\partial\xi_k} = \mathbf{z}_k^\top[\boldsymbol{\mu} - \boldsymbol{\eta}] &= 0, \quad k=4,5\\
            \mathbf{n} &\geq \mathbf{0} \\
            \boldsymbol{\eta} &\geq \mathbf{0} \\
            \eta_i n_i &= 0, \quad i=1,\dots,N.
        \end{split}
    \end{equation}
    The amounts of the aqueous species are strictly positive at the minimizer: the chemical potential of a solute contains the term $RT\ln m_s$, with a bounded activity coefficient, so that $\mu_s\to-\infty$ as $n_s\to0$, and a reaction producing the species would lower $G$ at an infinite rate. Water is never exhausted, since its amount changes by $-\xi_1+\xi_3-\xi_4$, at most about \SI{0.1}{\mol}, against $n_w\approx\SI{55.5}{\mol}$. Hence $\eta_i=0$ for all aqueous species, and only the two pure phases, calcite and the \ch{CO2} fluid, can have a nonzero multiplier. Since $\mathbf{z}_4$ and $\mathbf{z}_5$ have the entries $-1$ for calcite and $+1$ for \ch{CO2(g)}, respectively, and $\mathbf{z}_k^\top\boldsymbol{\mu}=\partial G/\partial\xi_k$, the stationarity conditions become
    \begin{equation}
        \frac{\partial G}{\partial\xi_4} = -\eta_\mathrm{cc}, \qquad \frac{\partial G}{\partial\xi_5} = \eta_\mathrm{g}.
    \end{equation}
    With $\eta_\mathrm{cc},\eta_\mathrm{g}\ge0$, $n_\mathrm{cc}=n^0_{\mathrm{cc}}-\xi_4$, $n_{\ch{CO2(g)}}=\xi_5$, and the complementarity conditions $\eta_\mathrm{cc}n_\mathrm{cc}=\eta_\mathrm{g}n_{\ch{CO2(g)}}=0$, the \gls{kkt} conditions reduce to
    \begin{equation}
    \begin{aligned}
        \frac{\partial G}{\partial\xi_5} &\ge 0, & \xi_5 &\ge 0, & \xi_5\,\frac{\partial G}{\partial\xi_5} &= 0,\\
        \frac{\partial G}{\partial\xi_4} &\le 0, & \xi_4 &\le n^0_{\mathrm{cc}}, & (n^0_{\mathrm{cc}} - \xi_4)\,\frac{\partial G}{\partial\xi_4} &= 0,
    \end{aligned}
    \end{equation}
    which are \Cref{eq:complementarity_carb} after dividing by $RT>0$. The remaining constraints, the lower bound of $\xi_4$ and the positivity of $n_{\ch{CO2(aq)}}$, involve aqueous species and are therefore inactive.
    
    In terms of chemical potentials,
    \begin{equation}
        \frac{\partial G}{\partial\xi_4} = \mu_{\ch{Ca^2+}} + 2\mu_{\ch{HCO3-}} - \mu_{\mathrm{cc}} - \mu_{\ch{CO2(aq)}} - \mu_w, \qquad
        \frac{\partial G}{\partial\xi_5} = \mu_{\ch{CO2(g)}} - \mu_{\ch{CO2(aq)}}.
    \end{equation}
    The second expression is negative when the dissolved \ch{CO2} is supersaturated with respect to the fluid, which explains the stability test used in the solver. Indeed, consider the solution of the fluid-absent problem ($\xi_5=0$), in which $\xi_4$ solves $\partial G/\partial\xi_4=0$ or is bounded by $n^0_\mathrm{cc}$. If $\partial G/\partial\xi_5\ge0$ there, all conditions hold and this is the solution. Otherwise, $\xi_5=0$ violates the first condition, so that the fluid must be present, and both conditions $\partial G/\partial\xi_4=\partial G/\partial\xi_5=0$ (with $\xi_4$ clamped at $n^0_\mathrm{cc}$ if the first is still negative at the bound) are solved simultaneously.

    \section{Supplementary information for the models}
    \label{sec:appendix_c}
    
    All the presented network architectures, hyperparameters, and training setups are summarized in \Cref{tab:config_combustion,tab:config_steam,tab:config_coke,tab:config_carb}.
    
    \begin{table}[ht]
    \centering
    \caption{Network configurations and hyperparameters for the methane combustion system.}
    \label{tab:config_combustion}
    \begin{tabular}{ll}
    \toprule
    \rowcolor{gray!20}
    \multicolumn{2}{l}{\textbf{Shared settings}} \\
    \midrule
    Inputs                & $T$, $P$ (standardized) \\
    Sampling              & Sobol, 40,000 training and 10,000 validation points \\
    Hidden layers         & 3 layers of 64 neurons, SiLU activation \\
    Output                & $\ln n_i$, then apply exponential \\
    Output initialization & zero weights, bias feasible composition \\
    Trainable parameters  & 8,902 \\
    Optimizer             & AdamW, learning rate $10^{-3}$ \\
    Scheduler             & CosineAnnealingLR ($\eta_\text{min}=1\times10^{-6}$) \\
    Batch size, epochs    & 256, 1,600 \\
    Positivity            & guaranteed by exponential output \\
    \midrule
    \rowcolor{gray!20}
    \multicolumn{2}{l}{\textbf{GEM-PINN}} \\
    \midrule
    Loss                  & $\mathcal{L}_\text{Gibbs}$ plus element balance \\
    Element balance       & augmented Lagrangian, $\rho=2\times10^{4}$, $\lambda_0=0$ \\
    \midrule
    \rowcolor{gray!20}
    \multicolumn{2}{l}{\textbf{Data driven}} \\
    \midrule
    Loss                  & MSE of $\ln n_i$ against \suite{Reaktoro} \\
    Element balance       & learned from data \\
    \bottomrule
    \end{tabular}
    \end{table}
    
    \begin{table}[ht]
    \centering
    \caption{Network configurations and hyperparameters for the steam reforming system.}
    \label{tab:config_steam}
    \begin{tabular}{ll}
    \toprule
    \rowcolor{gray!20}
    \multicolumn{2}{l}{\textbf{Shared settings}} \\
    \midrule
    Inputs                & $T$, $P$, $S/C$ (standardized) \\
    Sampling              & Sobol, 8,000 training and 2,000 validation points \\
    Hidden layers         & 3 layers of 64 neurons, SiLU activation \\
    Optimizer             & AdamW, learning rate $3\times10^{-3}$ \\
    Scheduler             & CosineAnnealingLR ($\eta_\text{min}=1\times10^{-6}$) \\
    Batch size, epochs    & 192, 800 \\
    \midrule
    \rowcolor{gray!20}
    \multicolumn{2}{l}{\textbf{GEM-PINN}} \\
    \midrule
    Output                & $\xi_1$, $\xi_2$ via sigmoid, then $\mathbf{n}=\mathbf{n}_p+Z\boldsymbol{\xi}$ \\
    Output initialization & zero weights, bias feasible composition \\
    Trainable parameters  & 8,706 \\
    Loss                  & $\mathcal{L}_\text{Gibbs}$ \\
    Element balance       & exact by null-space parametrization \\
    Positivity            & nested bounds on $\xi_1$, $\xi_2$ \\
    \midrule
    \rowcolor{gray!20}
    \multicolumn{2}{l}{\textbf{Data driven}} \\
    \midrule
    Output                & $\ln n_i$, then apply exponential \\
    Output initialization & zero weights, bias feasible composition \\
    Trainable parameters  & 8,901 \\
    Loss                  & MSE of $\ln n_i$ against \suite{Reaktoro} \\
    Element balance       & learned from data \\
    Positivity            & guaranteed by exponential output \\
    \bottomrule
    \end{tabular}
    \end{table}
    
    \begin{table}[ht]
    \centering
    \caption{Network configurations and hyperparameters for the steam reforming system with solid carbon.}
    \label{tab:config_coke}
    \begin{tabular}{ll}
    \toprule
    \rowcolor{gray!20}
    \multicolumn{2}{l}{\textbf{Shared settings}} \\
    \midrule
    Inputs                & $T$, $P$, $S/C$ (standardized) \\
    Sampling              & Sobol, $S/C$ stratified around the coke boundary, \\
                          & 8,000 training and 2,000 validation points \\
    Hidden layers         & 3 layers of 64 neurons, SiLU activation \\
    Optimizer             & AdamW, learning rate $3\times10^{-3}$ \\
    Scheduler             & CosineAnnealingLR ($\eta_\text{min}=1\times10^{-6}$) \\
    Batch size, epochs    & 192, 1,600 \\
    \midrule
    \rowcolor{gray!20}
    \multicolumn{2}{l}{\textbf{GEM-PINN}} \\
    \midrule
    Output                & $\xi_1$, $\xi_2$ via sigmoid, $\xi_3$ from complementarity, \\
                          & then $\mathbf{n}=\mathbf{n}_p+Z\boldsymbol{\xi}$ \\
    Output initialization & zero weights, bias feasible composition \\
    Trainable parameters  & 8,706 \\
    Loss                  & $\mathcal{L}_\text{Gibbs}$ \\
    Element balance       & exact by null-space parametrization \\
    Positivity            & nested bounds on $\xi_1$, $\xi_2$; $0\le\xi_3\le1-\xi_1$ \\
    \midrule
    \rowcolor{gray!20}
    \multicolumn{2}{l}{\textbf{GEM-PINN$_\text{smooth}$}} \\
    \midrule
    Output                & $\xi_1$, $\xi_2$, $\xi_3$ via sigmoid, then $\mathbf{n}=\mathbf{n}_p+Z\boldsymbol{\xi}$ \\
    Output initialization & zero weights, bias $(0.7,\,0.2,\,-3)$ \\
    Trainable parameters  & 8,771 \\
    Loss                  & $\mathcal{L}_\text{Gibbs}$ \\
    Element balance       & exact, by null-space parametrization \\
    Positivity            & nested bounds on $\xi_1$, $\xi_2$; $\xi_3=\sigma(\cdot)(1-\xi_1)$ \\
    \midrule
    \rowcolor{gray!20}
    \multicolumn{2}{l}{\textbf{Data driven}} \\
    \midrule
    Output                & $\ln n_i$ (5 gas species), then apply exponential; \\
                          & coke presence logit and amount \\
    Output initialization & zero weights, bias reference gas composition, 0 coke \\
    Trainable parameters  & 9,031 \\
    Loss                  & MSE of $\ln n_i$ + cross-entropy (coke presence) + MSE (coke amount) \\
    Element balance       & learned from data \\
    Positivity            & guaranteed by exponential (gas), softplus (coke) \\
    \bottomrule
    \end{tabular}
    \end{table}
    
    \begin{table}[ht]
    \centering
    \caption{Network configurations and hyperparameters for the \ch{CO2}--brine--calcite system.}
    \label{tab:config_carb}
    \begin{tabular}{ll}
    \toprule
    \rowcolor{gray!20}
    \multicolumn{2}{l}{\textbf{Shared settings}} \\
    \midrule
    Inputs                & $T$, $P$, $m$, $n^0_{\ch{CO2}}$, $n^0_{\mathrm{cc}}$ (standardized) \\
    Sampling              & Sobol, balanced across the four phase assemblages, \\
                          & 40,000 training and 10,000 validation points \\
    Hidden layers         & 3 layers of 64 neurons, SiLU activation \\
    Optimizer             & AdamW, learning rate $10^{-3}$ \\
    Scheduler             & CosineAnnealingLR ($\eta_\text{min}=1\times10^{-6}$) \\
    Batch size, epochs    & 256, 1,600 \\
    \midrule
    \rowcolor{gray!20}
    \multicolumn{2}{l}{\textbf{GEM-PINN}} \\
    \midrule
    Output                & $\xi_1$, $\xi_2$, $\xi_3$ in log space, $\xi_4$, $\xi_5$ from complementarity, \\
                          & then $\mathbf{n}=\mathbf{n}_p+Z\boldsymbol{\xi}$ \\
    Output initialization & zero weights, bias at typical trace amounts \\
    Trainable parameters  & 8,899 \\
    Loss                  & stationarity residuals of $\xi_1$, $\xi_2$, $\xi_3$ \\
    Element balance       & exact, by null-space parametrization \\
    Positivity            & exponential trace extents; $\xi_4$, $\xi_5$ within $\mathcal{P}_j$ \\
    \midrule
    \rowcolor{gray!20}
    \multicolumn{2}{l}{\textbf{Data driven}} \\
    \midrule
    Output                & $\ln n_i$ (7 aqueous species), then apply exponential; \\
                          & presence logits and fractions of \ch{CO2} fluid and calcite \\
    Output initialization & zero weights, bias at typical amounts (0 for phase heads) \\
    Trainable parameters  & 9,419 \\
    Loss                  & MSE of $\ln n_i$ + cross-entropy (phase presence) + MSE (phase fractions) \\
    Element balance       & learned from data \\
    Positivity            & exponential (aqueous), classifier (pure phases) \\
    \bottomrule
    \end{tabular}
    \end{table}

    \section*{Declaration of generative AI and AI-assisted tools}

    The authors used large language models (Claude Sonnet 5.5 and Opus 5.5) to support pre- and post-processing of results and to polish the manuscript language. The authors reviewed and edited the content as needed and take full responsibility for the published article.
    
    \section*{Acknowledgments}
    
    The authors gratefully acknowledge the Helmholtz Association of German Research Centers (HGF) and the Federal Ministry of Research, Technology and Space (BMFTR), Germany for supporting this work within the framework of the Innovation Pool project “DTN - Digital twins in nuclear waste disposal” and the Helmholtz Research Program “Nuclear Waste Management, Safety and Radiation Research” (NUSAFE). They also acknowledge the computing time on the supercomputer JURECA at Forschungszentrum Jülich under grant no.\ magie \cite{thornig_jureca_2021}.

	\bibliographystyle{elsarticle-num}  
	\bibliography{main}
	
\end{document}